\UseRawInputEncoding    
\documentclass[pra,aps,amsmath,amssymb,showkeys,showpacs,nofootinbib]{revtex4}
\usepackage[cp1251]{inputenc} 
\DeclareMathOperator{\sgn}{sgn}             
\usepackage{hyperref}                       
\hypersetup{hypertexnames=false}              
\usepackage{amssymb,amsmath,amsfonts,latexsym,amsbsy}
\usepackage{graphicx}                       
\usepackage{xcolor}                         
\newcommand{\be}{\begin{equation}}
\newcommand{\ee}{\end{equation}}
\newcommand{\bea}{\begin{eqnarray}}
\newcommand{\eea}{\end{eqnarray}}
\newcommand{\bc}{\begin{center}}
\newcommand{\ec}{\end{center}}

\newcommand{\q}{{\vec{\rm q}}}

\newcommand{\stackunder}[2]{\underset{#1}{#2}}
\newcommand%
{\MVV}%
[1]%
{{\langle\!\langle #1\rangle\!\rangle}}%
\newcommand%
{\MV}%
[1]%
{{\ll\!\!#1\!\!\gg}}%
\newcommand%
{\mvv}%
[1]%
{{<\!\!#1\!\!>}}%
\newcommand%
{\MMV}%
[1]%
{{\left\langle\!\!\left\langle #1\right\rangle\!\!\right\rangle}}%
\newcommand%
{\BK}%
[2]%
{\langle{#1}\!\mid\!{#2}\rangle}%
\renewcommand{\vec}[1]{\ensuremath{{\boldsymbol{#1}}}}
\renewcommand{\Xi}{\varXi}
\newcommand{\beas}{\setlength{\arraycolsep}{0pt}\begin{eqnarray}}
\newcommand{\eeas}{\end{eqnarray}\ignorespacesafterend}
  \allowdisplaybreaks             
\begin{document}

\clearpage
\preprint{}

\title{Thermodynamic functions of equilibrium relativistic ideal gases of
charged bosons, fermions, or paraparticles.}

\author{{\it  
S.E.~Korenblit 
\footnote{korenb@ic.isu.ru; 
${}^\dagger$vnaumov@theor.jinr.ru; 
${}^\#$yura.akberov@bk.ru}${}^{1,2}$, 
V.A.~Naumov 
${}^{\dagger\;2}$, 
Yu.D. Akberov 
${}^{\#\;1}$}.}

\affiliation{
\small ${}^{1}$Physics Faculty of Irkutsk State University, Irkutsk 664003, 
Gagarin blvd, 20, Russia. \\ 
\small ${}^{2}$Joint Institute for Nuclear Research, RU-141980, Dubna, Russia. 
}

\begin{abstract} 
New exact analytical representations are obtained for the equations of state of relativistic 
ideal quantum gases of particles and antiparticles in thermodynamic equilibrium with radiation 
or among different species, obeying various (para)statistics over an extended parameter  
domain. 
The universality and explicit relations between the representations for different statistics 
are established. The convergence regions for the corresponding power expansions are 
rigorously defined. The additional type of phase transitions for massless Bose gas is observed.
\end{abstract}

	 
		 
\maketitle

\pagenumbering{arabic}
\setcounter{page}{1}

\section{Introduction} \label{sec1}

Exact thermodynamic functions for ideal relativistic quantum gases, including approximations 
for varying degrees of relativism and degeneracy, are essential for the efficient modeling of 
numerous astrophysical phenomena and for investigating the properties of matter (hot, warm, or 
cold) across a wide range of densities, from low to ultra-high. The equations of state for 
ideal electron-positron and neutrino-antineutrino Fermi gases are fundamental to theories of 
massive stars and white dwarfs evolution \cite{W_GiK,W_Ksm,Grb_Rb_1,Hak}. 
As state functions for quark-antiquark plasmas, they are employed in various 
Big Bang cosmology scenarios to describe the early evolution of the Universe 
\cite{W_GiK,W_Ksm,Grb_Rb_1} and in QCD-inspired bag models of hadrons 
\cite{Bag_1,Bag_2,Kvs_2}. Furthermore, charged fields associated with gases 
of different statistics, including mutual transitions such as 
$Y\overline{Y}\rightleftharpoons X\overline{X}$, are incorporated into 
models of dark matter and quintessence \cite{Kt_Sh,Bruck,B_Ye_P,Roup}.

The investigation of various analytical representations for these functions has a long history
\cite{Nad,Toop,Guess,HW_1,HW_2,HW_3,Kod} and remains ongoing 
\cite{Jahan,Juwono,Fukush_Fa,Fukush_F,Fauss}. Of particular note are the works of Blinnikov et 
al. \cite{Bln_Rd,Blin,Bl_DB_Nd}. The use of the Mellin transform and contour integration 
allowed them to obtain exact representations for the state functions of a relativistic 
electron-positron Fermi gas over a wide range of parameters, regardless of the degree of 
degeneracy or relativism. 

In the present work, following the preliminaries in Sections \ref{sec2} and \ref{sec3}, we 
derive new exact representations for the state functions of relativistic ideal quantum gases 
composed of particles and antiparticles.
Our treatment encompasses Fermi, Bose, and parastatistics \cite{Lima}, considering systems in 
thermodynamic equilibrium either with a radiation field or between the different constituent 
species. 
A main result presented in Sections \ref{sec4}, \ref{sec5} or Appendix \ref{sec9} is the 
establishing a deep connection and underlying universalities between these different 
statistical frameworks.
We demonstrate in Sections \ref{sec4}--\ref{sec7} that the analytical structures previously 
identified solely for Fermi systems \cite{Bln_Rd} can be extended to Bose and parastatistics, 
and vice versa \cite{HW_3}. 
By utilizing the broadened analyticity range of these results, we propose a unified and 
straightforward derivation technique that clarifies the precise domains where the corresponding 
low- and high-temperature series expansions remain applicable for all aforementioned types of 
statistics (cf.\ Appendix \ref{sec10}). Section \ref{sec8} presents discussion and several 
conclusions, including those concerning the existence of additional phase transitions 
accompanying the Bose-Einstein condensation (BEC) of massless charged gases.

\section{Occupation numbers of single-particle states of ideal gases} \label{sec2}

The average occupation numbers (populations) of {\sl single-particle} states with energy 
$\varepsilon$ for ideal gases of, e.g. negatively charged fermions ($\eta=+1$), bosons 
($\eta=-1$), or particles with parastatistics of rank $\ell=1,2,3,\ldots$ at temperature $T$ 
and chemical potential $\mu^{(\eta)}_{-}$ or $\mu^{[\ell]}_{-}$ are given by \cite{Kvs_2}
(${\rm k}$ is Boltzmann's constant; $N_A$ is Avogadro's number):
\beas
&&
n_T^{(\eta)}(\varepsilon-\mu) = \frac{1}{e^{(\varepsilon-\mu)/{\rm k}T}+\eta}, 
\quad \mbox{for} \quad \mu\equiv \mu_-^{(\eta)}, 
\quad \mbox{with} \quad \mu_-^{(-1)}<\varepsilon_0,
\quad \mu_-^{(+1)}\gtrless\varepsilon_0; \quad \mbox{or}          
\label{1} \\
&&
n_T^{[\ell]}(\varepsilon-\mu) =  n_T^{(-1)}(\varepsilon-\mu)-
(\ell+1)n_T^{(-1)}\Bigl((\ell+1)(\varepsilon-\mu)\Bigr), \quad \mbox{for} \quad
\mu\equiv \mu_-^{[\ell]}\gtrless\varepsilon_0.                           
\label{2}
\eeas
For fermions, the correspondence is $(\eta=+1) \Longleftrightarrow [\ell=1]$, 
while for bosons, $(\eta=-1) \Longleftrightarrow [\ell=+\infty]$ holds only 
under the assumption of non-degenerate ``$\ell$-particles'' in the sense 
of a Fermi gas \cite{Toop}, when $\varepsilon>\mu$, e.g. $\varepsilon_0>\mu$, i.e.: 
\beas
n_T^{(+1)}(\epsilon)\equiv n_T^{[\ell=1]}(\epsilon),\;\mbox{ with }\;
\mu^{(+1)}_-\equiv \mu^{[1]}_-,\;\mbox{ but }\;
n_T^{(-1)}(\epsilon)=n_T^{[\ell=+\infty]}(\epsilon),\;\;\mu^{(-1)}_-=\mu^{[+\infty]}_- \;
\mbox{ only for }\;\epsilon=\varepsilon-\mu >0.
\label{3}
\eeas
Consequently, this limiting transition from para- to Bose-statistics exhibits specific 
mathematical complications addressed in Appendix \ref{sec11} below, while for parastatistics 
\eqref{2} of any finite rank $\ell$, as with the Fermi case in \eqref{1}, at $T=0$ we still 
have for these ``$\ell$-particles'' a Fermi step function at 
$\varepsilon_F=\varepsilon^{[\ell]}_F=\mu^{[\ell]}_-(T=0)>\varepsilon_0\geqslant 0$ 
(with the height $\ell$ and the width $\varepsilon_F-\varepsilon_0$ from the threshold 
$\varepsilon_0$). For $\ell\to +\infty$ this function asymptotically approaches the singular 
$\delta$-functional behavior \eqref{8}, \eqref{8_0} below, characteristic of a Bose condensate 
\cite{Kvs_2}. Specifically, for finite $\ell$, $T\geqslant 0$, and $\epsilon\gtrless 0$, it is 
a monotonically decreasing function of $\epsilon=\varepsilon-\mu$, with:
\beas
&&
n_{T}^{[\ell]}(\epsilon)>0, \quad n_{T}^{[\ell]}(-\infty)=\ell, \quad 
n_{T}^{[\ell]}(0) = \ell/2, \quad n_{T}^{[\ell]}(+\infty)=+0, \quad 
n_{T=0}^{[\ell]}(\varepsilon-\mu)\longrightarrow\ell\,
\theta\left(\varepsilon^{[\ell]}_F-\varepsilon\right)\theta(\varepsilon-\varepsilon_0).
\label{4}
\eeas
Since the particles of the ideal gases under consideration are non-interacting (neglecting 
their mutual Coulomb and other potential interactions) and are characterized solely by kinetic 
energy (besides their mass $m$), each total energy $\varepsilon$ depends on the momentum 
$\mathbf{p}$ only, with $p=|\mathbf{p}|$ and $\varepsilon(p)=c(p^2+(mc)^2)^{1/2}$. 
Consequently, the number of states $\overline{\gamma}$ in a volume $V$ between the threshold 
$\varepsilon_0=mc^2$ and $\varepsilon$ is determined by the momentum $p(\varepsilon)$ via 
$cp(\varepsilon)=(\varepsilon^2-\varepsilon_0^2)^{1/2}$, yielding (for the speed 
of light $c$, Planck's constant $h=2\pi\hbar$, and the degeneracy factor $g$, with
$g\to g_s=2s+1$ provided that no internal degrees of freedom other than spin $s$ are present):
\beas
\overline{\gamma}(\varepsilon,V) = \frac{{g}V}{h^3}\frac{4\pi p^3(\varepsilon)}{3} 
\longrightarrow \frac{4\pi{g}V}{3(hc)^3}\left(\varepsilon^2-\varepsilon^2_0\right)^{3/2}
\stackunder{m\to 0}{\longrightarrow}\frac{A_s}{3}V\varepsilon^3, \quad 
A_s=\frac{4\pi{g}}{(hc)^3}.
\label{6} 
\eeas
Then at $T=0$, for the Fermi energy $\varepsilon_F=\varepsilon(p_F)$ with Fermi momentum 
$p_F\equiv p(\varepsilon_F)$, from \eqref{4}, \eqref{6} one has:
\beas
&& 
N^{[\ell]}_{-}=\ell\,\overline{\gamma}(\varepsilon_F,V)=
\ell\,\frac{{g}V}{h^3}\frac{4\pi p^3_F}{3},\quad p_F=
h\left(\frac{3\overline{\rm n}^{[\ell]}_-}{4\pi{g}\ell}\right)^{1/3}\!\!
\stackunder{\ell\to +\infty}{\longrightarrow }0,\;\,\mbox{ whence,}\;\; 
\varepsilon^{[\ell]}_F\to \varepsilon_0+\frac{p^2_F}{2m}
\stackunder{\ell\to +\infty}{\longrightarrow }\varepsilon_0>0,               
\label{7} \\
&& 
\mbox{with} \quad n_{T=0}^{[\ell]}(\varepsilon-\mu)\stackunder{\ell\to+\infty}{\longrightarrow}
\ell \frac{p^2_F}{2m}\delta\left(\varepsilon_0-\varepsilon\right)=
\ell^{1/3}\frac{h^2}{2m}\left(\frac{3\overline{\rm n}^{[\ell]}_-}{4\pi{g}}\right)^{2/3}
\delta\left(\varepsilon_0-\varepsilon\right),\;\; \mbox{ for }\;\;
\overline{\rm n}^{[\ell]}_{\mp} \equiv \overline{\rm n}^{[\ell]}_{\mp}(T,\mu_{\mp})=
\frac{N^{[\ell]}_{\mp}}V,   
\label{8} \\
&&
\mbox{but for }\;\,\varepsilon_0=0,\;\,\mbox{ with }\;\,\varepsilon^{[\ell]}_F=c p_F\to 0,\;\, 
\mbox{ one has }\;\, n_{T=0}^{[\ell]}(\varepsilon-\mu)
\stackunder{\ell\to+\infty}{\longrightarrow}\ell c p_F\delta(\varepsilon)=\ell^{2/3}
hc\left(\frac{3\overline{\rm n}^{[\ell]}_-}{4\pi{g}}\right)^{1/3}\delta(\varepsilon), 
\label{8_0}  
\eeas
where $\overline{\rm n}^{[\ell]}_{\mp}$ are the concentrations of ``$\ell$-particles'' with 
opposite charges (which, in a general sense, can be any conserved Noetherian or topological 
charges with any sign). 
Thus, in the limit $T \to 0$, an ideal gas obeying parastatistics with a finite rank 
$\ell \gg 1$ exhibits properties of both statistics -- though it is closer to Fermi statistics 
than to Bose statistics \cite{Kvs_2}. Despite the fact that 
$\mu^{[\ell]}_-\to \varepsilon_F\geqslant\varepsilon_0$ here, such an ``$\ell$-regularization'' 
\cite{Kvs_2} turns out to be effective for describing the Bose condensate as a limit of the 
Fermi step \eqref{4} also for the charged ``$\ell$-particles''. The role of the factors 
$\ell^{1/3}$ and $\ell^{2/3}$ will be discussed in Section \ref{sec8_B} and Appendix 
\ref{sec11}. 

In the above-mentioned states of thermodynamic (including chemical) equilibrium of 
relativistic charged particles, which is also maintained by the reactions of pair 
creation/annihilation of the type $Y\overline{Y}\rightleftharpoons X\overline{X}$, the chemical 
potentials of all antiparticles are equal in magnitude and opposite in sign to those of the 
particles \cite{W_GiK,W_Ksm}. For instance, since $e^-+e^+\rightleftharpoons 
N\gamma$ and $e^-+e^+\rightleftharpoons \nu+\overline{\nu}$ (for a simplified case of one 
generation with single-flavor Dirac neutrinos for illustration 
(cf. Section \ref{sec8_C})), it follows that
\beas
&&
\mu_+^{(\eta)}+\mu_-^{(\eta)} = \mu_{\nu} + \mu_{\overline{\nu}} = 0,\;\;\mbox{ so that }\;\; 
\mu_-^{(\eta)}=-\mu_+^{(\eta)}\to\mu, \;\; \mbox{ as well as } \;\; 
\mu_-^{[\ell]} = -\mu_+^{[\ell]} \to \mu.  
\label{5}
\eeas
Thus, all conserved charges and, consequently, the chemical potentials of particles and 
antiparticles have opposite signs \cite{W_Ksm,Grb_Rb_1}. It should be emphasized that, 
strictly speaking \cite{Hak}, in the relativistic case only local quantities, such as 
concentrations \eqref{8} and other densities introduced below, possess physical meaning as 
intensive thermodynamic variables, similarly to $T$, $\mu$, and the pressure $P$.
In view of \eqref{4}, \eqref{7}--\eqref{8_0}, hereinafter, for the sake of brevity, we will 
refer to the case $|\mu|>\varepsilon_0$ as ``degenerate'' in the sense of Fermi- and 
``$\ell$-particles'' \cite{Toop} for all gases of charged particles under consideration. 

\section{Equations of equilibrium state of relativistic charged gases.}  \label{sec3}

The grand thermodynamic potentials of particles and antiparticles are given by \cite{Kvs_2}:
\beas
&& 
-\mathcal{J}^{(\eta)}_{\mp}(T,V,\mu)=VP^{(\eta)}_{\mp}(T,\mu)=
\int\limits^\infty_{\varepsilon_0}d\varepsilon\,\overline{\gamma}(\varepsilon,V)
n_T^{(\eta)}(\varepsilon\mp\mu),\quad \mbox{whence, their full pressure is} 
\label{9} \\
&& 
\Pi^{(\eta)}(T,\mu)\equiv P^{(\eta)}_{-}+P^{(\eta)}_{+}=\frac{A_s}{3}
\int\limits^\infty_{\varepsilon_0}d\varepsilon\left(\varepsilon^2-\varepsilon^2_0\right)^{3/2} 
\left[n_T^{(\eta)}(\varepsilon-\mu) + n_T^{(\eta)}(\varepsilon+\mu)\right]\equiv 
\Pi^{(\eta)}(T,-\mu), 
\label{10} 
\eeas
with $\Pi^{(+1)}\equiv\Pi_{F}$ and $\Pi^{(-1)}\equiv\Pi_{B}$, and so on. The replacement 
$(\eta)\mapsto[\ell]$ for $\ell=1,2,3,\ldots,$ further means:
\beas
&& 
\Pi^{(\eta)}(T,\mu;m)\mapsto  
\Pi^{[\ell]}(T,\mu;m) = \Pi_B(T,\mu;m)-(\ell+1)\Pi_B(T/(\ell+1),\mu;m), \quad 
\mbox{or equivalently}
\label{12} \\
&& 
\Pi^{[\ell]}(T,\mu;m) = \Pi_B(T,\mu;m)-(\ell+1)^{-3}\Pi_B(T,(\ell+1)\mu;(\ell+1)m),\quad 
\mbox{with} \quad \Pi^{[\ell=1]}\equiv\Pi_{F}, 
\label{13}
\eeas
where definitions \eqref{1}, \eqref{2}, \eqref{6}, \eqref{10} are used with obvious 
substitutions of parameters and integration variables for the second term in \eqref{2}.
According to \eqref{1}, \eqref{8}, \eqref{5}, \eqref{9}, \eqref{10}, the entropy and charge 
densities take the form \cite{Kvs_2}: 
\beas
&& 
\sigma^{(\eta)}(T,\mu)=\frac{S_\eta}V=
\left(\frac{\partial}{\partial T}\Pi^{(\eta)}(T,\mu)\right)_{\mu},\quad 
\overline{Q}^{(\eta)}(T,\mu)=\frac{Q_\eta}V=
\left(\frac{\partial}{\partial\mu}\Pi^{(\eta)}(T,\mu)\right)_{T}\equiv
-\overline{Q}^{(\eta)}(T,-\mu), \;\mbox{ whence:}
\label{14} \\
&& 
\overline{Q}^{(\eta)}(T,\mu)=\int\limits^\infty_{\varepsilon_0}d\varepsilon
\frac{{\cal D}(\varepsilon,V)}V \left[n_T^{(\eta)}(\varepsilon-\mu)- 
n_T^{(\eta)}(\varepsilon+\mu)\right]\equiv
\overline{\rm n}_{-}^{(\eta)}-\overline{\rm n}_{+}^{(\eta)}=
\sgn(\mu) \left(\frac{\partial}{\partial|\mu|}\Pi^{(\eta)}(T,|\mu|)\right)_{T},\;\mbox{ with} 
\quad
\label{15} \\
&& 
\mbox{the density of states }\; 
{\cal D}(\varepsilon,V)\equiv\frac{d\overline{\gamma}(\varepsilon,V)}{d\varepsilon}\to
A_s V\varepsilon\left(\varepsilon^2-\varepsilon^2_0\right)^{1/2},\;
\mbox{ by utilizing \eqref{6}, so that}\; 
{\cal D}(\varepsilon_0,V)=0,
\label{16} \\
&&
\mbox{and }\;\,
\left(\frac{\partial}{\partial\mu}\overline{Q}^{(\eta)}(T,\mu)\right)_{T}=
\int\limits^\infty_{\varepsilon_0}d\varepsilon
\left[n_T^{(\eta)}(\varepsilon-\mu)+n_T^{(\eta)}(\varepsilon+\mu)\right]
\frac{d}{d\varepsilon}\frac{{\cal D}(\varepsilon,V)}V \equiv
\left[\overline{\rm n}_{-}^{(\eta)}\right]^2 K^{(\eta)}_{T-}+
\left[\overline{\rm n}_{+}^{(\eta)}\right]^2 K^{(\eta)}_{T+},
\label{16_1}
\eeas
for corresponding compressibilities $K^{(\eta)}_{T\mp}$ of charged components. 
For parastatistics the definitions \eqref{12}, \eqref{14} yield: 
\beas
&&
\sigma^{[\ell]}(T,\mu)=\sigma_B(T,\mu)-\sigma_B(T/(\ell+1),\mu), \qquad
\overline{Q}^{[\ell]}(T,\mu)=\overline{Q}_B(T,\mu)-(\ell+1)\overline{Q}_B(T/(\ell+1),\mu). 
\label{16_0} 
\eeas
The derivative \eqref{16_1} is positive-definite, which means that 
$\overline{Q}^{(\eta)}(T,\mu)$ is a monotonically increasing function of $\mu$ in the cases of 
Fermi and parastatistics \eqref{4}; then the sign of $\mu$ indicates whether particles 
outnumber antiparticles or vice versa. However, for the bosonic case, this can hold 
true only when $|\mu|<\varepsilon_0$ and provided that no Bose–Einstein condensation occurs 
(cf. Section \ref{sec8_A}). 
Thus, different conventions for the sign of $\mu$ and the definitions of particle and 
antiparticle can be adopted for different statistics.
The thermodynamic equations of state for such an equilibrium plasma are obtained by excluding 
the chemical potential $\mu$ \eqref{1}, \eqref{5} from the equations of pressure \eqref{10}, 
entropy \eqref{14}, enthalpy and energy \eqref{17}, \eqref{18} below, by expressing it from 
\eqref{15} through the temperature $T$ and the stable particles (baryon) number density 
$\varrho N_A\neq 0$, which compensate the excess charge density $\overline{Q}^{(\eta)}\neq 0$ 
under the condition of electrical neutrality of the entire medium \cite{Bln_Rd}: 
$|\overline{Q}^{(\eta)}(T,\mu)|=|\varrho N_A\overline{\rm q}|$ (where $\overline{\rm q}$ is 
the average charge per baryon), and the same with the replacement of $(\eta)\mapsto[\ell]$ in 
\eqref{14}, \eqref{15}, \eqref{16_1}. This electroneutrality condition, being a conserved 
initial condition for all systems under consideration, with the fixed compensating charge 
density $\varrho N_A\overline{\rm q}\neq 0$ ensures the thermodynamic equilibrium with 
$\mu\neq 0$, but its absence can destroy the equilibrium 
relations \eqref{5}. Following \cite{W_Ksm}, we extend the range of $\mu$ as a free parameter, 
not restricted in advance, for all types of statistics. Such an extension for 
$\mu_-^{[\ell]}=\mu$ is necessarily assumed in parastatistic definitions \eqref{2}, 
\eqref{12}, \eqref{13}, \eqref{16_0}.     

Then for the degenerate case with $|\mu|>\varepsilon_0>0$, only one of the average Bose 
occupation numbers $n_T^{(-1)}(\epsilon)$ in \eqref{10}, \eqref{15}, \eqref{16_1} necessarily 
has a singularity (a first-order pole) at $\epsilon=\varepsilon-|\mu|=0$, passing through 
which, it changes its sign \cite{Anch}. 
However, since the truly conserved physical quantity with a definite $C$-parity, defined for 
this equilibrium state, is precisely the $C$-odd difference \eqref{15} of the concentrations 
\eqref{8} \cite{HW_1} (cf. Section \ref{sec8}), which does not have a fixed sign, such a 
change of sign of one of the terms in the integrand ($n_T^{(-1)}(\epsilon)<0$) over the finite 
range $\varepsilon_0<\varepsilon<|\mu|$ does not invalidate the entire integral in 
\eqref{15}, \eqref{10}, or \eqref{16_1}. 
As shown below, it exists as a real value in the sense of the principal value (v.p.) \eqref{43} 
for any real $\mu$, and reproduces the known exact bosonic expansion \cite{HW_3} for pressure 
\eqref{10} and the known approximations of $\overline{Q}^{(\eta)}$ \eqref{15} at small $\mu$ 
\cite{W_Ksm} for massless case for both statistics (cf. Section \ref{sec5_1}). 
This interpretation, previously adopted by Guess \cite{Guess}, naturally extends the 
applicable range in $\mu$ of the expansions derived in \cite{HW_2,HW_3} to other statistics as 
well, enabling an independent alternative proof of the results presented here, in a manner 
similar to \cite{Bln_Rd} (cf. Appendix \ref{sec9}). 

In the units with $c=1$, $\hbar=1$, where $\varepsilon_0=mc^2\to m$, $h\to 2\pi$, 
$A_s\to g/(2\pi^2)$, we define the energy density $u^{(\eta)}$ and enthalpy density 
${\rm w}^{(\eta)}$ (the same definitions hold for $(\eta)\mapsto[\ell]$), as well as 
the dimensionless variables $\beta$, $\phi$, $b$, as:
\beas
&&
u^{(\eta)}=\frac{{\cal U}_\eta}V,\quad {\rm w}^{(\eta)}=\frac{{\cal W}_\eta}V;\;\;
\mbox{ and }\;\;
\beta=\frac{\varepsilon_0}{{\rm k}T}\to\frac{m}{{\rm k}T},\quad \phi=\frac{\mu}{{\rm k}T},
\quad b=\frac{\phi}{\beta}=\frac{\mu}{\varepsilon_0}\to\frac{\mu}m. 
\label{17} \\
&& 
\mbox{Then (cf. \cite{Kvs_2}):}\;\;
{\rm w}^{(\eta)}\equiv u^{(\eta)}+\Pi^{(\eta)}=
T\left(\frac{\partial}{\partial T}\Pi^{(\eta)}(T,\phi)\right)_{\phi}=
-\beta\left(\frac{\partial}{\partial\beta}\Pi^{(\eta)}(\beta,\phi)\right)_{\phi} 
\label{18} \\
&& 
=b\left(\frac{\partial}{\partial b}
\Pi^{(\eta)}(b,\phi)\right)_{\phi}\equiv 
T\left(\frac{\partial}{\partial T}\Pi^{(\eta)}(T,\mu)\right)_{\mu}+
\mu\left(\frac{\partial}{\partial\mu}\Pi^{(\eta)}(T,\mu)\right)_{T}\equiv 
T\sigma^{(\eta)}+\mu\overline{Q}^{(\eta)}. 
\nonumber 
\eeas

\section{Representations of state functions.} \label{sec4}    

Our resulting representations admit two equivalent formulations as the high-temperature 
and the new low-temperature ones. Being a direct albeit nontrivial generalization of the Fermi 
representation from Refs.~\cite{Bln_Rd,Blin,Bl_DB_Nd}, they also use the digamma function 
$\psi(z)$, defined as the logarithmic derivative of the gamma function $\Gamma(z)$, albeit with 
different complex arguments, together with its known properties and integral representations 
for ${\rm Re}\,z>0$ \cite{VTF_1,Gr_R,Pr_Br_Mr}:
\beas
&&  
\psi(z)=\frac{\Gamma^\prime(z)}{\Gamma(z)}, \qquad 
\psi(1+z)=\frac{1}z+\psi(z)=-\gamma_{\ni}+\sum^\infty_{n=1}\frac{z}{n(n+z)}=\ln z+\frac{1}{2z}-
2\int\limits^\infty_0\frac{d\xi\;\xi}{\left(e^{2\pi\xi}-1\right)(\xi^2+z^2)}, 
\label{19} \\
&& 
(\ell+1)\psi\Bigl(1+(\ell+1)z\Bigr)-\psi(1+z)=(\ell+1)\psi\Bigl((\ell+1)z\Bigr)-\psi(z)
=\sum^\ell_{r=1}\psi\left(\frac{r}{\ell+1}+z\right)+(\ell+1)\ln(\ell+1).  
\nonumber \\
&& 
\mbox{For }\;\, w=w(x)=\phi+\beta x=\beta(b+x), \quad \;
1-\delta_{\pm\eta,1}\equiv\delta_{\mp\eta,1}\equiv\frac{1\mp\eta}2,\;\mbox{ with }\;
z=0\pm\frac{iw}{2\pi}, \quad {\rm Im}\,w=0, 
\label{20} \\
&& 
\mbox{we have: }\;\frac1{0+iw}+\frac1{0-iw}=2\pi\delta(w),\quad 
(\ell+1)\delta\Bigl((\ell+1)w\Bigr)=\delta(w),\quad \ell=1,2,3,\ldots,\;\mbox{ and introduce:}
\label{20_0} \\
&& 
\Psi_{(+1)}(w)\equiv\Psi_F(w)=\psi\left(\frac{1}2+\frac{iw}{2\pi}\right)+
\psi\left(\frac{1}2-\frac{iw}{2\pi}\right)=
2{\rm Re}\,\psi\left(\frac{1}2+\frac{iw}{2\pi}\right)\equiv \Psi_{[\ell=1]}(w),
\label{22} \\
&& 
\Psi_{(-1)}(w)\equiv\Psi_B(w)=\psi\left(1+\frac{iw}{2\pi}\right)+
\psi\left(1-\frac{iw}{2\pi}\right)=2{\rm Re}\,\psi\left(1+\frac{iw}{2\pi}\right),\;\;
\mbox{ i.e. }
\nonumber \\
&& 
\Psi_{(\eta)}(w)=\psi\left(1-\frac{\delta_{\eta,1}}2+\frac{iw}{2\pi}\right)+
\psi\left(1-\frac{\delta_{\eta,1}}2-\frac{iw}{2\pi}\right)=
2{\rm Re}\,\psi\left(1-\frac{\delta_{\eta,1}}2+\frac{iw}{2\pi}\right),\;\;\mbox{ so that:}
\label{23} \\
&& 
\Psi_{(\eta)}(w)=\ln\left(\frac{w}{2\pi}\right)^2+\delta_{-\eta,1} 2\pi^2\delta(w)+
2\eta\, \Phi^{(\eta)}\left(w\right), \;\;\mbox{ where: }\;\eta=\pm 1,\;\;\mbox{ and}
\label{21} \\
&&
\Phi^{(\eta)}\left(w(x)\right)=
{\rm v.p.}\int\limits^\infty_0\frac{dt\;2\,t}{\left(e^{t}+\eta\right)\left(t^2-w^2(x)\right)}=
{\rm v.p.}\int\limits^\infty_0\frac{d\tau\;2\,\tau}{\left(e^{\beta\tau}+\eta\right)
\left(\tau^2-(x+b)^2\right)}=
\label{32} \\
&& 
={\rm v.p.}\int\limits^\infty_0\frac{d\xi\;2\,\xi}{\left(e^{\phi\xi}+\eta\right)
\left(\xi^2-(1+x/b)^2\right)}=
{\rm v.p.}\int\limits^\infty_0\frac{d\epsilon\;2\,\epsilon}
{\left(e^{\epsilon/{\rm k}T}+\eta\right)\left(\epsilon^2-(\mu+mx)^2\right)},\;\; 
\mbox{ as well as:}
\nonumber \\
&& 
\Psi_{[\ell]}(w)\equiv (\ell+1)\Psi_B\Bigl((\ell+1)w\Bigr)-\Psi_B(w)-2(\ell+1)\ln(\ell+1),
\;\;\mbox{ or (cf. \eqref{C_1}--\eqref{C_3} below)} 
\label{24} \\
&& 
\Psi_{[\ell]}(w)\equiv\sum^\ell_{r=1}\left[\psi\left(\frac{r}{(\ell+1)}+\frac{iw}{2\pi}\right)
+\psi\left(\frac{r}{(\ell+1)}-\frac{iw}{2\pi}\right)\right]=
\sum^\ell_{r=1}2{\rm Re}\,\psi\left(\frac{r}{(\ell+1)}+\frac{iw}{2\pi}\right), \;\;\mbox{ or}
\label{24_0} \\
&& 
\Psi_{[\ell]}(w)=\ell\,\ln\left(\frac{w}{2\pi}\right)^2+
{\rm v.p.}\int\limits^\infty_0\frac{4\;dt\;t}{(t^2-w^2)}
\left[\frac{1}{e^{t}-1}-\frac{\ell+1}{e^{(\ell+1)t}-1}\right]\equiv 
\ell\,\ln\left(\frac{w}{2\pi}\right)^2+2\Phi^{[\ell]}(w). 
\label{25} 
\eeas
Then, since \eqref{22}--\eqref{25} are even functions of $w$, we obtain new representations 
for $\Pi^{(\eta)}$ \eqref{10} and $\Pi^{[\ell]}$ \eqref{12}, \eqref{13} as even functions of 
$\mu$ (i.e., as even functions of $\phi$ or $b$), which constitute some of the main results of 
this work:
\beas
&& 
\Pi^{(\eta)}(\beta,\phi)=\frac{A_s}{3}m^4\Biggl\{\frac{1}{\beta^4}
\left[(8-\delta_{\eta,1})\frac{\pi^4}{60}+(2-\delta_{\eta,1})\frac{\pi^2}2\phi^2
+\eta\frac{\phi^4}4\right]  
\label{41} \\
&& 
-\frac{1}{4\beta^2}\left[(2-\delta_{\eta,1})\pi^2+\eta 3\phi^2\right]+
\delta_{-\eta,1}\,\theta(\beta^2-\phi^2)\frac{\pi}{\beta^4}\left(\beta^2-\phi^2\right)^{3/2}
\nonumber \\
&& 
\left.+\eta\,\frac{3}8\left[\ln\frac{4\pi}{\beta}+\frac{3}4\right]+
\frac{\eta}{2\pi}\int\limits^1_{-1}dx\left(1-x^2\right)^{3/2}
\Psi_{(\eta)}\left(w(x)\right)\right\}\equiv\Pi^{(\eta)}(\beta,-\phi),\;\;\mbox{ or }\;
\nonumber \\
&& 
\Pi^{(\eta)}(\beta,\phi)=\frac{A_s}{3}m^4\Biggl\{
\frac{1}{\beta^4}\left[(8-\delta_{\eta,1})\frac{\pi^4}{60}+
(2-\delta_{\eta,1})\frac{\pi^2}2\phi^2\right]-(2-\delta_{\eta,1})\frac{\pi^2}{4\beta^2} 
\label{42} \\
&& 
+\eta\,\theta(\phi^2-\beta^2)\underbrace{\left[\frac{3}8\ln\left|b+\left(b^2-1\right)^{1/2}
\right|-\frac{3}8 b\left(b^2-1\right)^{1/2}+\frac{b}4\left(b^2-1\right)^{3/2}\right]} 
\nonumber \\
&& 
\left. +\frac{1}{\pi}\int\limits^1_{-1}dx \left(1-x^2\right)^{3/2}
\Phi^{(\eta)}\left(w(x)\right)\right\}\equiv\Pi^{(\eta)}(\beta,-\phi),
\;\;\mbox{ for }\;b\equiv\frac{\phi}{\beta}=\frac{\mu}m; 
\nonumber \\
&& 
\Pi^{[\ell]}(T,\mu;m)=\frac{A_s}3\Biggl\{
\left[\left(1-\frac1{(\ell+1)^3}\right)8\frac{\pi^4}{60}({\rm k}T)^4+
\left(1-\frac1{(\ell+1)}\right)\pi^2\mu^2({\rm k}T)^2+\frac{\ell}4 \mu^4\right] 
\label{28} \\ 
&&
-\left(1-\frac1{(\ell+1)}\right)m^2\frac{\pi^2}2({\rm k}T)^2-\ell\,m^2\frac{3}4\mu^2 
\nonumber \\
&& 
\left. +\ell\,\frac{3}8 m^4\left[\ln\left(\frac{4\pi {\rm k}T}m\right)+\frac{3}4\right]+
\frac{m^4}{2\pi}
\int\limits^1_{-1}dx\left(1-x^2\right)^{3/2}\Psi_{[\ell]}\left(w(x)\right)\right\}
\equiv\Pi^{[\ell]}(T,-\mu;m), \;\;\mbox{ or}
\nonumber \\
&& 
\Pi^{[\ell]}(T,\mu;m)=\frac{A_s}3\Biggl\{
\left(1-\frac1{(\ell+1)^3}\right)8\frac{\pi^4}{60}({\rm k}T)^4+
\left(1-\frac1{(\ell+1)}\right)\pi^2\mu^2({\rm k}T)^2
\label{29} \\
&& 
-\left(1-\frac1{(\ell+1)}\right)m^2\frac{\pi^2}2({\rm k}T)^2
\nonumber \\
&&  
+\ell\,\theta(|\mu|-m)\underbrace{
\left[\frac{3}8 m^4\ln\left|\frac{\mu+\left(\mu^2-m^2\right)^{1/2}}m
\right|-\frac{3}8 m^2\mu\left(\mu^2-m^2\right)^{1/2}+\frac{\mu}4\left(\mu^2-
m^2\right)^{3/2}\right]}
\nonumber \\
&& 
\left. +\frac{m^4}{\pi}\int\limits^1_{-1}dx\left(1-x^2\right)^{3/2}
\Phi^{[\ell]}\left(w(x)\right)\right\}\equiv \Pi^{[\ell]}(T,-\mu;m). 
\nonumber 
\eeas
The various $\theta$-functions used here for convenience actually all have the same meaning 
(and similarly for $\theta(m-|\mu|)$):
\beas
&&
\theta(|\mu|-m)=\theta(\mu^2-m^2)=\theta(b^2-1)=\theta(\phi^2-\beta^2).
\label{Tht}
\eeas
Here $A_s m^4 \propto (mc^2)^4(hc)^{-3}=mc^2(h/mc)^{-3}$ has the dimension of pressure, i.e. 
energy density. 
The first high-temperature representations \eqref{41} for $\eta=1$ and \eqref{28} for 
$\ell=1$ reproduce the result of \cite{Bln_Rd,Blin,Bl_DB_Nd}.
The second new low-temperature representations \eqref{42} and \eqref{29} will be obtained by 
substituting the representations \eqref{21}, \eqref{32}, \eqref{25} into the first ones 
\eqref{41}, \eqref{28}, respectively, where the principal value for 
$\left(t^2-w^2\right)^{-1}$ in the integrands \eqref{32} arises automatically from the 
representation \eqref{19}, by taking into account \eqref{20}--\eqref{21}, similar to the 
$\delta$-function \eqref{20_0} in \eqref{21}. 

The first lines (first square brackets) of the high-temperature representations \eqref{41},  
\eqref{28} define the total pressure in the ultrarelativistic limit $m=0$.
All these formulas, as shown below, define expansions in powers of the mass $m$ or ${\rm k}T$, 
analogous to those presented also in \cite{Bl_DB_Nd}. Because in \eqref{32}, \eqref{25} 
$\Phi^{(\eta)}\left(w\right)\sim\Phi^{[\ell]}\left(w\right)\sim({\rm k}T)^2\to 0$ for $T\to0$ 
(cf. \eqref{56} below), the $\underbrace{\mbox{second line}}$ 
in \eqref{42}, as well as the $\underbrace{\mbox{third line}}$ 
in \eqref{29}, describe the pressure of an absolutely cold degenerate gas with $T=0$. Although 
at $T\to 0$ it formally corresponds only to the first ``electronic'' term (with $\mu>0$) in 
\eqref{10}, it preserves the property of the entire expression \eqref{10} at $T>0$ of being an 
even function of $\mu$ (this property will manifest itself in a nontrivial way in Section 
\ref{sec6}; cf. \eqref{52_0}–\eqref{56_0} below), if one takes into account the definite 
analytic properties of the power functions included in \eqref{29}, where for $|\mu|>m$ at 
$\mu\mapsto e^{\pm i\pi}\mu$ one has: 
\beas
&& 
\left(\mu^2-m^2\right)^{1/2}\mapsto e^{\pm i\pi}\left|\mu^2-m^2\right|^{1/2},\quad 
\left(\mu^2-m^2\right)^{3/2}\mapsto e^{\pm 3i\pi}\left|\mu^2-m^2\right|^{3/2}, 
\label{31}
\eeas
for selected analytical branches of these multivalued functions of $\mu$ as positive at 
$\mu>m$, and similarly for the corresponding functions of $b$ in \eqref{42} at $b>1$ (as well 
as for the same functions of ${\rm B}$ in \eqref{51}--\eqref{52_0} below). Alternatively, 
we can equivalently consider the quantities \eqref{10}, \eqref{14}, \eqref{18} as 
functions of variables $|\mu|$ and $\sgn(\mu)$, similar to \eqref{15}.  

The functions \eqref{19}, \eqref{22}, \eqref{23}, \eqref{24} have no logarithmic branching 
points, 
being meromorphic with a finite number of poles in any finite part of the complex plane $w$.   
These can arise only as a result of integration with respect to $x$. In this way, the 
logarithmic contribution to $\eta\underbrace{{\rm F}_0(b)}$ also appears at $T\to 0$ in the 
pressure \eqref{42}, \eqref{29} at $|\mu|>m$ across all degenerate Fermi, Bose, and ``$\ell$''  
gases, being negative only for the Bose gas, because ${\rm F}_0(B)\geqslant 0$ for 
$B\geqslant 1$ (cf. \eqref{52}--\eqref{53} below). 
Nevertheless, it disappears in the non-degenerate case $|\mu|<m$, which then allows a direct 
limiting transition in \eqref{29} as $\ell\to+\infty$ (cf.\ \eqref{3}) from parastatistics to 
Bose statistics \eqref{42}, since from \eqref{25} one already has, even before the 
$x$-integration in \eqref{29}, $\displaystyle 
\lim_{\ell\to+\infty}\Phi^{[\ell]}(w)=\Phi^{(-1)}(w)$ (cf.\ Appendix \ref{sec11}). 

From \eqref{14}, \eqref{18}, for the densities of entropy, charge, enthalpy, and energy, 
integrating over $x$ by parts, we find:
\beas
&& 
T\sigma^{(\eta)}(T,\mu)=\frac{A_s}3\Biggl\{
\left[(8-\delta_{\eta,1})\frac{\pi^4}{15}({\rm k}T)^4+
(2-\delta_{\eta,1})\pi^2\mu^2({\rm k}T)^2\right]
\label{33} \\
&& 
-(2-\delta_{\eta,1})m^2\frac{\pi^2}2({\rm k}T)^2+
\delta_{-\eta,1}\theta(m-|\mu|)\pi {\rm k}T\left(m^2-\mu^2\right)^{3/2}
\nonumber  \\
&& 
\left. +\eta\frac{3}{8}m^4+\eta\frac{m^4}{2\pi}\int\limits^1_{-1}dx
\left[4\left(1-x^2\right)^{3/2}-3\left(1-x^2\right)^{1/2}-3bx\left(1-x^2\right)^{1/2}\right]
\Psi_{(\eta)}\left(w(x)\right)\right\},\;\mbox{ or}
\nonumber \\
&& 
T\sigma^{(\eta)}(T,\mu)=\frac{A_s}3\Biggl\{
\left[(8-\delta_{\eta,1})\frac{\pi^4}{15}({\rm k}T)^4+(2-
\delta_{\eta,1})\pi^2\mu^2({\rm k}T)^2\right]-(2-\delta_{\eta,1})m^2\frac{\pi^2}2({\rm k}T)^2
\label{34}  \\ 
&& 
\left. +\frac{m^4}{\pi}\int\limits^1_{-1}dx
\left[4\left(1-x^2\right)^{3/2}-3\left(1-x^2\right)^{1/2}-3bx\left(1-x^2\right)^{1/2}\right]
\Phi^{(\eta)}\left(w(x)\right)\right\}, \quad \;b=\frac{\mu}m, 
\nonumber \\
&& 
\mu\overline{Q}^{(\eta)}(T,\mu)=-\mu\overline{Q}^{(\eta)}(T,-\mu)=\frac{A_s}3\Biggl\{
\biggl[(2-\delta_{\eta,1})\pi^2({\rm k}T)^2\mu^2+\eta\mu^4\biggr]
\label{37}  \\ 
&& 
\left. -\eta\frac{3}2 m^2\mu^2-\delta_{-\eta,1}\theta(m-|\mu|)
3\pi {\rm k}T\mu^2\left(m^2-\mu^2\right)^{1/2}+
\eta\mu\frac{m^3}{2\pi}\int\limits^1_{-1} dx\,3x \left(1-x^2\right)^{1/2}
\Psi_{(\eta)}\left(w(x)\right)\right\},\;\mbox{ or}
\nonumber \\ 
&& 
\overline{Q}^{(\eta)}(\beta,b)=\frac{A_s}{3}m^3\left\{
(2-\delta_{\eta,1})\frac{\pi^2}{\beta^2}b+\eta\theta(b^2-1)\left(b^2-1\right)^{3/2}+
\frac{1}{\pi}\int\limits^1_{-1} dx 3x \left(1-x^2\right)^{1/2}
\Phi^{(\eta)}\left(w(x)\right)\right\},
\label{38} \\
&& 
{\rm w}^{(\eta)}(T,\mu)=\frac{A_s}3\Biggl\{
\left[(8-\delta_{\eta,1})\frac{\pi^4}{15}({\rm k}T)^4+(2-
\delta_{\eta,1})2\pi^2\mu^2({\rm k}T)^2+\eta\mu^4\right]
\label{35}  \\ 
&& 
-m^2\left[(2-\delta_{\eta,1})\frac{\pi^2}2 ({\rm k}T)^2+\eta\frac{3}2\mu^2\right]+
\delta_{-\eta,1}\theta(m-|\mu|){\rm k}T\left[4\left(m^2-\mu^2\right)^{3/2}-
3m^2\left(m^2-\mu^2\right)^{1/2}\right]
\nonumber \\
&& 
\left.  +\eta\frac{3}8m^4+\eta\frac{m^4}{2\pi}\int\limits^1_{-1}dx
\left[4\left(1-x^2\right)^{3/2}-3\left(1-x^2\right)^{1/2}\right]
\Psi_{(\eta)}\left(w(x)\right)\right\},\;\mbox{ or}
\nonumber \\
&& 
{\rm w}^{(\eta)}(\beta,\phi)=\frac{A_s}{3}m^4\Biggl\{\frac{1}{\beta^4}
\left[(8-\delta_{\eta,1})\frac{\pi^4}{15}+(2-\delta_{\eta,1})2\pi^2\phi^2\right]-
(2-\delta_{\eta,1})\frac{\pi^2}{2\beta^2}
\label{36}  \\ 
&& 
\left. +\eta\,\theta(\phi^2-\beta^2)b\left(b^2-1\right)^{3/2}+
\frac{1}{\pi}\int\limits^1_{-1}dx
\left[4\left(1-x^2\right)^{3/2}-3\left(1-x^2\right)^{1/2}\right]
\Phi^{(\eta)}\left(w(x)\right)\right\},   \quad \; b=\frac{\phi}{\beta},
\nonumber \\
&& 
u^{(\eta)}(\beta,\phi)=\frac{A_s}{3}m^4\Biggl\{
\frac{3}{\beta^4}\left[(8-\delta_{\eta,1})\frac{\pi^4}{60}+(2-\delta_{\eta,1})\frac{\pi^2}2\phi^2
+\eta\frac{\phi^4}4\right]
\label{39} \\
&& 
-\frac{1}{4\beta^2}\left[(2-\delta_{\eta,1})\pi^2+\eta 3\phi^2\right]-
\delta_{-\eta,1}\theta(\beta^2-\phi^2)\frac{3\pi}{\beta^2}\left(\frac{\phi}{\beta}\right)^2
\left(\beta^2-\phi^2\right)^{1/2}
\nonumber \\
&& 
\left.+\eta\,\frac{3}8\left[\frac{1}4-\ln\frac{4\pi}{\beta}\right]-
\frac{\eta}{2\pi}\int\limits^1_{-1} dx\,3x^2 \left(1-x^2\right)^{1/2}
\Psi_{(\eta)}\left(w(x)\right)\right\},\;\mbox{ or}
\nonumber \\
&& 
u^{(\eta)}(\beta,\phi)=\frac{A_s}{3}m^4\Biggl\{
\frac 3{\beta^4}\left[(8-\delta_{\eta,1})\frac{\pi^4}{60}+
(2-\delta_{\eta,1})\frac{\pi^2}2\phi^2\right]-(2-\delta_{\eta,1})\frac{\pi^2}{4\beta^2}
\label{40} \\
&&   
+\eta\,\theta(\phi^2-\beta^2)\left[\frac{3}4 b\left(b^2-1\right)^{3/2}+
\frac{3}8 b\left(b^2-1\right)^{1/2}-\frac{3}8\ln\left|b+\left(b^2-1\right)^{1/2}\right|\right]
\nonumber \\
&&  
\left. -\frac{1}{\pi}\int\limits^1_{-1}dx\,3x^2\left(1-x^2\right)^{1/2}
\Phi^{(\eta)}\left(w(x)\right)\right\}, 
\quad \mbox{ for }\;\,b\equiv\frac{\phi}{\beta}=\frac{\mu}m.  
\nonumber  
\eeas
The first lines (first square brackets)  
in \eqref{33}, \eqref{37}, \eqref{35}, \eqref{39} describe again the ultrarelativistic limit 
of the corresponding quantities. The expressions \eqref{34}, \eqref{38}, \eqref{36}, 
\eqref{40}, in view of \eqref{Tht}, will be used below to define the behavior of these 
quantities at $T\to 0$. 
The representations for parastatistics, analogous to \eqref{33}--\eqref{40}, can be obtained 
by applying definitions \eqref{14} and \eqref{18} to representations \eqref{28} and \eqref{29}, 
or by making the substitutions given in Eqs.~\eqref{16_0}. 
 
\section{Proof of representations.} \label{sec5}
\subsection{Massless case.} \label{sec5_1}

We start with generalization of the ultrarelativistic case $m=0$ of \cite{Blin,Bl_DB_Nd}. 
Let us set in \eqref{1}, \eqref{5} for the sake of definiteness the chemical potentials of 
fermions and antibosons are positive $\mu^{(+1)}_-,\,\mu^{(-1)}_+>0$, so the chemical 
potentials of bosons and antifermions are negative  
$\mu^{(-1)}_-,\,\mu^{(+1)}_+<0$, with $\mu^{(\eta)}_-\to \mu$, and set 
$\varsigma\equiv\left({\rm k}T\right)^{-1}$, i.e.  
$\phi^{(\eta)}_{\mp}=\varsigma\mu^{(\eta)}_{\mp}$ with $\phi^{(\eta)}_-\to \phi=\varsigma\mu$.  
We define the real-valued functions of a real variable $y$ for any $\lambda\geqslant 0$ and 
$\eta=\pm 1$, where for antibosons with $y>0$, $\eta\to -1$ the integrals are understood in the 
sense of the Cauchy principal value (v.p.), that is: 
\beas
&&  
{\cal F}^{(\eta)}_\lambda(y)=
\lim_{\rho\to 0}\left[\int\limits^{y-\rho}_0+\int\limits^\infty_{y+\rho}\right]
\frac{x^\lambda\;dx}{e^{x-y}+\eta},\;\;\,\mbox{ so that: }\;\;\,
\frac{d{\cal F}^{(\eta)}_\lambda(y)}{dy}=\lambda{\cal F}^{(\eta)}_{\lambda-1}(y), \quad \;
\lambda>0.  
\label{43} \\ 
&& 
\mbox{Then }\;\;
{\cal F}^{(\eta)}_0(y)={\rm v.p.}\int\limits^\infty_0\frac{dx}{e^{x-y}+\eta}=
{\rm v.p.}\;\frac 1{\eta} \int\limits^1_0\frac{d\xi}{\xi+\eta e^{-y}}=
\eta\ln\biggl|1+\eta e^y\biggr|,\;\mbox{ since }\; \eta^2=1.
\nonumber \\
&& 
\mbox{Whence: }\;\,{\cal F}^{(\eta)}_0(y)-{\cal F}^{(\eta)}_0(-y)=
\eta\ln\biggl|\eta e^y\biggr|=\eta y=\frac{d}{dy}
\left[{\cal F}^{(\eta)}_1(y)+{\cal F}^{(\eta)}_1(-y)\right], 
\nonumber \\
&& 
{\cal F}^{(\eta)}_1(y)+{\cal F}^{(\eta)}_1(-y)=2{\cal F}^{(\eta)}_1(0)+\frac{\eta}2y^2=
\frac{1}2\,\frac{d}{dy}\left[{\cal F}^{(\eta)}_2(y)-{\cal F}^{(\eta)}_2(-y)\right],
\nonumber \\
&& 
{\cal F}^{(\eta)}_2(y)-{\cal F}^{(\eta)}_2(-y)=4{\cal F}^{(\eta)}_1(0)y+\frac{\eta}3y^3=
\frac{1}3\,\frac{d}{dy}\left[{\cal F}^{(\eta)}_3(y)+{\cal F}^{(\eta)}_3(-y)\right], 
\label{44} \\
&& 
{\cal F}^{(\eta)}_3(y)+{\cal F}^{(\eta)}_3(-y)=
2{\cal F}^{(\eta)}_3(0)+6{\cal F}^{(\eta)}_1(0)y^2+\eta\,\frac{y^4}4, \; 
\mbox{ and so on;}
\label{45} \\
&&  
\mbox{for integer }\;j\geqslant 1:\;\;
{\cal F}^{(\eta)}_{j-1}(y)+(-1)^j {\cal F}^{(\eta)}_{j-1}(-y)=\frac{1}{j}\,
\frac{d}{dy}\left[{\cal F}^{(\eta)}_j(y)-(-1)^j {\cal F}^{(\eta)}_j(-y)\right]. 
\nonumber
\eeas
By means of definitions of Riemann zeta-function $\zeta(\lambda)$ in \cite{VTF_1,Gr_R}, one 
has:  
\beas
&& 
{\cal F}^{(\eta)}_\lambda(0)=\left(1-\delta_{\eta,1}2^{-\lambda}\right)
{\cal F}^{(-1)}_\lambda(0)\equiv\left(1-\delta_{\eta,1}2^{-\lambda}\right)
\Gamma(\lambda+1)\zeta(\lambda+1),
\label{46} \\
&& 
6{\cal F}^{(\eta)}_1(0)=(2-\delta_{\eta,1})\frac{\pi^2}{2},\quad 
2{\cal F}^{(\eta)}_3(0)=(8-\delta_{\eta,1})\frac{\pi^4}{60},\quad 
{\cal F}^{(-1)}_1(0)=\frac{\pi^2}{6}, \quad {\cal F}^{(-1)}_3(0)=\frac{\pi^4}{15}. 
\label{47_1}
\eeas
Then \eqref{10} with \eqref{6} and \eqref{16} for $\,m=0\,$ as     
$\,{\cal D}(\varepsilon,V)=A_s V\varepsilon^2\,$, recasts to: 
\bea
&& 
-J_\eta(T,V,\mu)=V\Pi^{(\eta)}(T,\mu)=V\left(P^{(\eta)}_{-}+P^{(\eta)}_{+}\right)=
\frac 13\,{\cal U}_\eta(T,V,\mu)=\frac 13 \left(U^{(\eta)}_{-}+U^{(\eta)}_{+}\right)
\label{47}   \\
&&  
=\frac{1}3A_s V({\rm k}T)^4\left[{\cal F}^{(\eta)}_3(\phi)+{\cal F}^{(\eta)}_3(-\phi)\right]=
\frac{A_s}3 V({\rm k}T)^4\left[2{\cal F}^{(\eta)}_3(0)+6{\cal F}^{(\eta)}_1(0)\phi^2+
\frac{\eta}4\phi^4\right],\;\mbox{ or}
\nonumber  \\
&& 
\Pi^{(\eta)}(T,\mu)=\frac{A_s}3\left[2{\cal F}^{(\eta)}_3(0)({\rm k}T)^4+
6{\cal F}^{(\eta)}_1(0)({\rm k}T)^2\mu^2+\frac{\eta}4\mu^4 \right]\equiv\Pi^{(\eta)}(T,-\mu). 
\label{47_0}  
\eeas
Thus, in view of \eqref{14}, \eqref{15}, \eqref{44} for these definitely degenerate cases with  
arbitrary $\mu$ and $T>0$ one has: 
\beas
&& 
T\sigma^{(\eta)}(T,\mu)=\frac{4}3 A_s ({\rm k}T)^4 \left[2{\cal F}^{(\eta)}_3(0)+
3{\cal F}^{(\eta)}_1(0)\phi^2\right]>0, \qquad \eta=\pm 1, 
\label{48} \\
&& 
\overline{Q}^{(\eta)}(T,\mu)=
A_s ({\rm k}T)^3\left[{\cal F}^{(\eta)}_2(\phi)-{\cal F}^{(\eta)}_2(-\phi)\right]=
A_s ({\rm k}T)^3\left[4{\cal F}^{(\eta)}_1(0)\phi+\frac{\eta}3\phi^3\right], 
\label{50}  
\eeas
that is \eqref{41}, \eqref{33}, \eqref{37} for $m=0$. The first order in $\phi$ in 
\eqref{50} yields Weinberg's result \cite{W_Ksm} \# (3.3.10) for both statistics. 
Note that $\overline{Q}^{(\eta)}(T,\mu=0)\equiv 0$, but in \eqref{50} 
$\overline{Q}^{(-1)}(T,\mu)=0$ also for $|\phi^{(-1)}|=\pi\sqrt{2}$, and although in 
\eqref{47_0} it is always $\Pi_F(T,\mu)>0$, however, the Bose system itself can become 
unstable, because
\beas
&&
u_B(T,\mu)<0,\quad \left(\mbox{together with}\;\;\Pi_B(T,\mu)<0\right), \;\,\mbox{ for }\;\,
|\phi^{(-1)}|>|\overline{\phi}_B|=\pi\sqrt{2}\left(1+\sqrt{17/15}\right)^{1/2}>2\pi. 
\label{50_Uns}  
\eeas

\begin{figure}[hbtp]
\centering
\includegraphics[width=\textwidth]{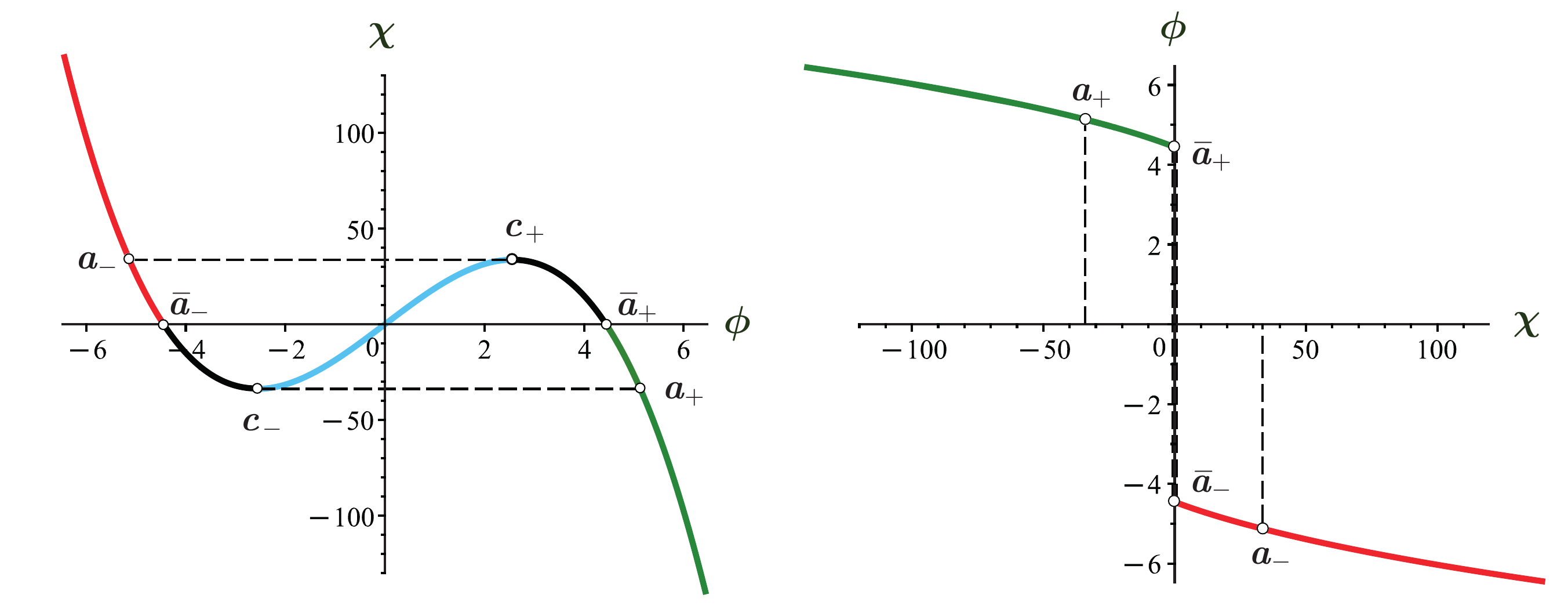}
\caption{(Color online) The function $\chi(\phi)\equiv 2\varkappa^{(-1)}(\phi)$ \eqref{50_0} 
(left panel). The solution $\phi^{(-1)}_{\gg}(\chi/2)$ \eqref{500_2}, \eqref{50_BC_0} 
(right panel).
}
\label{fig:phichi}
\end{figure}

\begin{figure}[hbtp]
\centering
\includegraphics[width=\textwidth]{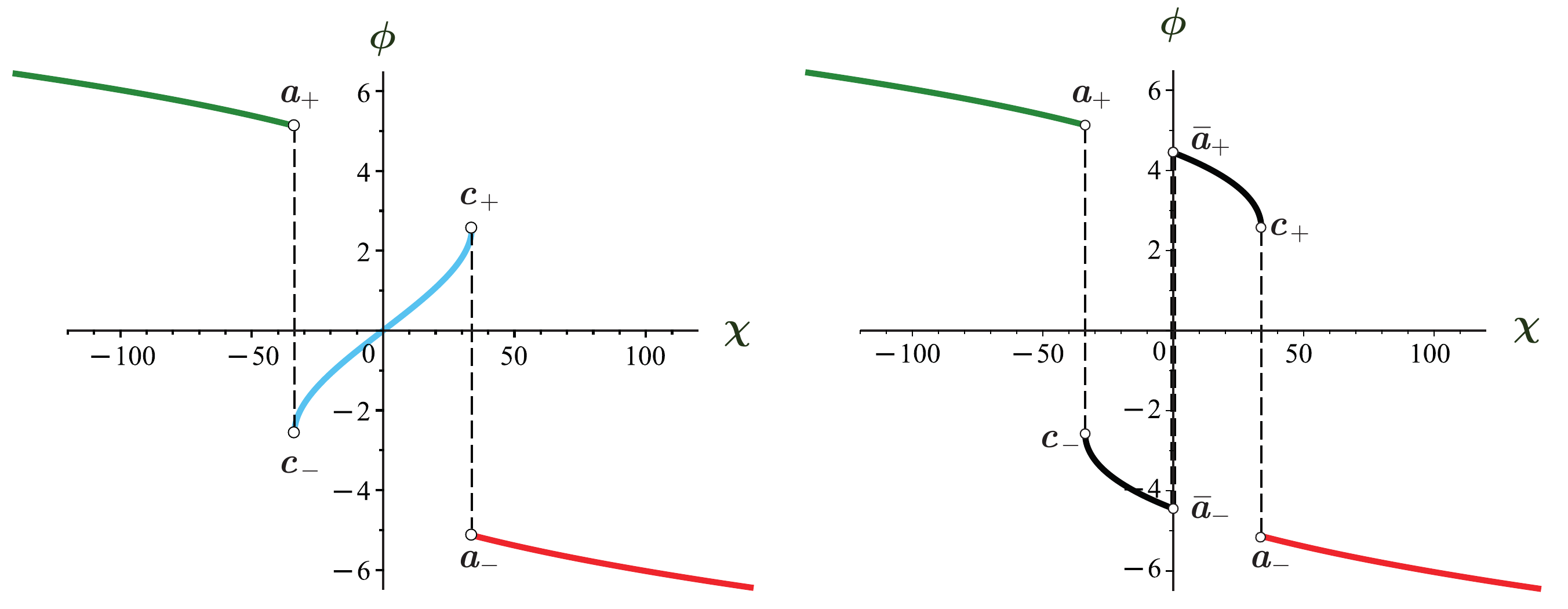}
\caption{(Color online) The solution \eqref{500_2} with $\phi^{(-1)}_{\ll}(\chi/2)$ 
\eqref{50_BC_1} (left panel). The solution \eqref{500_2} with $\phi^{(-1)}_{<>}(\chi/2)$ 
\eqref{50_BC} (right panel).
}
\label{fig:phichi_1}
\end{figure}

The ``incomplete'' cubic equations \eqref{50} have exact solutions $\phi^{(\eta)}(\varkappa)$ 
as odd functions of dimensionless degeneracy parameters $\varkappa$. For 
\beas
&& 
2\varkappa^{(\eta)}=\phi\left[12{\cal F}^{(\eta)}_1(0)+\eta\phi^2\right]=
\eta\phi^3+(2-\delta_{\eta,1})\pi^2\phi \equiv 2\varkappa^{(\eta)}(\phi),
\;\;\mbox{ where}
\label{50_0}  \\
&&  
\varkappa=\varkappa^{(\eta)}\left(\overline{Q}^{(\eta)},T\right)=
\frac{3\overline{Q}^{(\eta)}}{2A_s ({\rm k}T)^3}, \;\,\mbox{ with }
\;\, {\rm K}^{(+1)}(\varkappa)=\varkappa^2+\left(\frac{\pi^2}3\right)^3>0, \quad 
{\rm K}^{(-1)}(\varkappa)=\varkappa^2-\left(\frac{2\pi^2}3\right)^3>0:   
\label{500_0} \\
&& 
\phi^{(+1)}\left(\overline{Q}^{(+1)},T\right)\equiv \phi^{(+1)}(\varkappa) =
\left[\varkappa+\sqrt{{\rm K}^{(+1)}(\varkappa)}\right]^{1/3}+
\left[\varkappa-\sqrt{{\rm K}^{(+1)}(\varkappa)}\right]^{1/3}\gtrless 0,\;\mbox{ for }\;
\overline{Q}^{(+1)}\gtrless 0, 
\label{500_1}\\
&& 
\phi^{(-1)}_{\gg}\left(\overline{Q}^{(-1)},T\right)\equiv \phi^{(-1)}_{\gg}(\varkappa)=
\left[-\varkappa+\sqrt{{\rm K}^{(-1)}(\varkappa)}\right]^{1/3}+
\left[-\varkappa-\sqrt{{\rm K}^{(-1)}(\varkappa)}\right]^{1/3}\lessgtr 0,\;\mbox{ for }\;
\overline{Q}^{(-1)}\gtrless  0.  
\label{500_2}
\eeas
These unique real roots for both statistics exactly correspond to the choice of particles and 
antiparticles in the beginning of this section. 
It is easy to see that among the three real roots arising for Bose gas, when in \eqref{500_0} 
${\rm K}^{(-1)}(\varkappa)\leqslant 0$, only the root \eqref{500_2} continues to satisfy the 
same condition \eqref{500_2}. E.g. for ${\rm K}^{(-1)}(\hat{\varkappa})=0$ one has:     
\beas
&&
\hat{\varkappa}=\pm\left(2\pi^2/3\right)^{3/2},\quad 
\phi^{(-1)}_{\gg}(\hat{\varkappa})\equiv \hat{\phi}^{(-1)}_{\gg}=-2\hat{\varkappa}^{1/3}=
-\sgn(\hat{\varkappa})\,2\pi\sqrt{2/3}\equiv 
-\sgn\left(\overline{Q}^{(-1)}\right)2\pi\sqrt{2/3}.    
\label{500_3} 
\eeas
However, according to the behavior \eqref{50_0} of $2\varkappa^{(-1)}(\phi)$ on the left panel 
of Fig.~\ref{fig:phichi}, in the domain $|\varkappa|<|\hat{\varkappa}|$ where 
${\rm K}^{(-1)}(\varkappa)<0$, there exist two additional real roots 
$\phi^{(-1)}_{\ll}(\varkappa)$ and $\phi^{(-1)}_{<>}(\varkappa)$, satisfying conditions 
opposite to \eqref{500_2}: 
\beas
&& 
\mbox{For }\;\;
\sqrt{{\rm K}^{(-1)}(\varkappa)}=i\sqrt{\left|{\rm K}^{(-1)}(\varkappa)\right|}, \quad 
{\cal A}_{\pm}=
\left[-\varkappa\pm i\sqrt{\left|{\rm K}^{(-1)}(\varkappa)\right|}\right]^{1/3},\;
\mbox{ there are:} 
\nonumber \\
&&
\phi^{(-1)}_{\ll}\left(\overline{Q}^{(-1)},T\right)\equiv \phi^{(-1)}_{\ll}(\varkappa)=
-\frac{1}{2}\left({\cal A}_+ +{\cal A}_-\right)-
i\frac{\sqrt{3}}{2}\left({\cal A}_+ -{\cal A}_-\right)\gtrless 0,\;\mbox{ for }\;
\overline{Q}^{(-1)}\gtrless 0,  
\label{50_BC_1} \\
&&
\phi^{(-1)}_{<>}\left(\overline{Q}^{(-1)},T\right)\equiv \phi^{(-1)}_{<>}(\varkappa)=
-\frac{1}{2}\left({\cal A}_+ +{\cal A}_-\right)+
i\frac{\sqrt{3}}{2}\left({\cal A}_+ -{\cal A}_-\right)\gtrless 0,\;\mbox{ for }\;
\overline{Q}^{(-1)}\gtrless 0,   
\label{50_BC} \\
&&
\mbox{whereas, as before, }\,\;\phi^{(-1)}_{\gg}(\varkappa)={\cal A}_+ +{\cal A}_-\lessgtr 0,
\;\,\mbox{ for }\;\,
\overline{Q}^{(-1)}\gtrless  0.    
\label{50_BC_0} 
\eeas
Along with the root \eqref{500_2} in the domain $|\varkappa|>|\hat{\varkappa}|$, they also 
yield odd, almost everywhere convex, single-valued and consequently at least piecewise 
continuous bosonic functions $\phi^{(-1)}(\varkappa)$, shown respectively on the left and 
right panels of Fig.~\ref{fig:phichi_1} and differing from the root 
$\phi^{(-1)}_{\gg}(\varkappa)$  \eqref{500_2}, \eqref{50_BC_0}, depicted on the 
right panel of Fig.~\ref{fig:phichi}. 
The roots \eqref{500_1} and \eqref{500_2} yield the asymptotic behavior of the chemical 
potentials as $\phi^{(\eta)}\to\infty$ for $\varkappa\to\infty$ (i.e., 
$\overline{Q}^{(\eta)}\to\infty$ or $T\to 0$):  
\beas
&& 
\phi^{(+1)}(\varkappa)\simeq \left(2\varkappa\right)^{1/3}\left[1-
\frac{\pi^2}{3\left(2\varkappa\right)^{2/3}}\right], \;\;\mbox{ or }\;\;
\mu_F\left(\overline{Q}_F,T\right)\simeq\left(\frac{3\overline{Q}_F }{A_s}\right)^{1/3}
\left[1-\frac{(\pi{\rm k}T )^2}{3}\left(\frac{A_s}{3\overline{Q}_F}\right)^{2/3}\right],  
\label{50_BC_2} \\
&& 
\phi^{(-1)}_{\gg}(\varkappa)\simeq -\left(2\varkappa\right)^{1/3}\left[1+
\frac{2\pi^2}{3\left(2\varkappa\right)^{2/3}}\right], \;\;\mbox{ or }\;\;
\mu^{\gg}_B\left(\overline{Q}_B,T\right)\simeq-\left(\frac{3\overline{Q}_B }{A_s}\right)^{1/3}
\left[1+\frac{2(\pi{\rm k}T )^2}{3}\left(\frac{A_s}{3\overline{Q}_B }\right)^{2/3}\right]. 
\label{50_BC_21}
\eeas
The roots \eqref{500_1}, \eqref{50_BC_1} reproduce the approximation \cite{W_Ksm} for small 
$\mu$ for both statistics, given also by \eqref{50} as $\phi\to 0$ for $\varkappa\to 0$, with 
$\overline{Q}^{(\eta)}\to 0$ or $T\to+\infty$:  
\beas
&& 
\phi^{(+1)}(\varkappa)\simeq\frac{2\varkappa}{\pi^2},\;\,\mbox{ or }\;\, 
\mu_F\left(\overline{Q}_F,T\right)\simeq\frac{3\overline{Q}_F }{A_s(\pi{\rm k}T )^2}, \;\,
\mbox{ and }\;\; \phi^{(-1)}_{\ll}(\varkappa)\simeq\frac{\varkappa}{\pi^2},
\;\,\mbox{ or }\;\,
\mu^{\ll}_B\left({\overline{Q}}_B,T\right)\simeq\frac{3{\overline{Q}}_B}{2 A_s(\pi{\rm k}T)^2}, 
\label{50_BC_3} \\
&&
\mbox{whereas \eqref{50_BC}, \eqref{50_BC_0} yield }\;
\phi^{(-1)}_{\gg}(\varkappa)\stackunder{\varkappa\to\mp 0}{\longrightarrow}\pm\pi\sqrt{2}
\stackunder{\varkappa\to\pm 0}{\longleftarrow}\phi^{(-1)}_{<>}(\varkappa),\;\mbox{ or }\;
\mu^{\gg}_B\left(0,T\right)=\mu^{<>}_B\left(0,T\right)=\pm\pi\sqrt{2}\ {\rm k}T. 
\label{500_50}
\eeas
It is seen: (i) that the Bose asymptotic \eqref{50_BC_21} violates the stability condition 
following from \eqref{50_Uns}; ans (ii) that for $\varkappa\to\hat{\varkappa}\pm 0$, the 
branches of $\phi^{(-1)}(\varkappa)$, composed of solutions \eqref{500_2}, \eqref{50_BC_1} as 
well as of \eqref{500_2}, \eqref{50_BC}, shown on left and right panels of 
Fig.~\ref{fig:phichi_1}, experience the jumps of the height 
$\Delta\hat{\phi}^{(-1)}=-3|\hat{\varkappa}|^{1/3}=-\pi\sqrt{6}$. They appear on going from 
the values $\hat{\phi}^{(-1)}_{\gg}=-2\hat{\varkappa}^{1/3}$ \eqref{500_3} at the points 
$a_{\mp}$ to the values 
$\hat{\phi}^{(-1)}_{\ll}=-\hat{\phi}^{(-1)}_{\gg}/2=\hat{\varkappa}^{1/3}\equiv
\sgn(\hat{\varkappa})\pi\sqrt{2/3}$ at the points $c_{\pm}$ respectively, or vice versa. 
Corresponding discontinuities of chemical potentials (from left to right) and the respective 
values of densities are functions of $T$ only (cf. \eqref{8_5} below): 
\beas
&&
\Delta\hat{\mu}_{C1}(T)=\Delta\hat{\phi}^{(-1)}\ {\rm k}T=-3|\hat{\varkappa}|^{1/3}{\rm k}T, 
\quad \mbox{for} \quad \overline{Q}_{C1}(T)=\frac 2{3}\hat{\varkappa}A_s({\rm k}T)^3. 
\label{8_20}
\eeas
Other branches, composed of the solutions \eqref{500_2}, \eqref{50_BC_0} and of 
\eqref{500_2}, \eqref{50_BC}, depicted on both right panels of Fig.~\ref{fig:phichi} 
and Fig.~\ref{fig:phichi_1} respectively, contain the discontinuity at the point 
$\varkappa=0$ between the values \eqref{500_50} at the points $\overline{a}_{\mp}$, with 
\beas
&&
\Delta\phi^{(-1)}_{<>}(0)=-\Delta\phi^{(-1)}_{\gg}(0)=2\pi\sqrt{2}, \;\;\mbox{ or with }\;\;
\Delta\mu^{<>}_B\left(0,T\right)=-\Delta\mu^{\gg}_B\left(0,T\right)=2\pi\sqrt{2}\ {\rm k}T. 
\label{8_2}
\eeas
The values \eqref{500_3}, \eqref{500_50} satisfy the stability condition with 
$\overline{\varkappa}=-\sgn(\overline{\phi}_B)\pi^3\sqrt{34/15}
\left(1+\sqrt{17/15}\right)^{1/2}$ from \eqref{50_Uns}, \eqref{50_0}:  
$|\varkappa|<|\overline{\varkappa}|$, $|\phi^{(-1)}|<|\overline{\phi}_B|$. 
We postpone further discussion of the role of these solutions in BEC until Section \ref{sec8}.

For parastatistics of rank $\ell=1,2,3,\ldots$ corresponding expressions \eqref{12}, 
\eqref{16_0} take the forms $(T>0)$: 
\beas
&&
\Pi^{[\ell]}(T,\mu)=\frac{A_s}3 
\left[\left(1-\frac1{(\ell+1)^3}\right)2\frac{\pi^4}{15}({\rm k}T)^4+
\left(1-\frac1{(\ell+1)}\right)\pi^2\mu^2({\rm k}T)^2+\frac{\ell}4 \mu^4\right]>0,  
\label{500_4} \\
&&
T\sigma^{[\ell]}(T,\mu)=T\left(\frac{\partial}{\partial T}\Pi^{[\ell]}(T,\mu)\right)_{\mu}= 
\frac{A_s}3 \left[\left(1-\frac1{(\ell+1)^3}\right)8\frac{\pi^4}{15}({\rm k}T)^4+
\left(1-\frac1{(\ell+1)}\right)2\pi^2\mu^2({\rm k}T)^2\right]>0, 
\label{500_5} \\
&&
\overline{Q}^{[\ell]}(T,\mu)=
\left(\frac{\partial}{\partial\mu}\Pi^{[\ell]}(T,\mu)\right)_{T}=
\frac{A_s}3\left[\left(1-\frac1{(\ell+1)}\right)2\pi^2\mu({\rm k}T)^2+\ell\mu^3\right],\;\;
\mbox{ so that for }\;\phi=\frac{\mu}{{\rm k}T}: 
\label{500_6} \\
&&
\phi^3+\frac{2\pi^2}{\ell+1}\phi-2\varkappa^{[\ell]}=0,\;\;\, \mbox{ with }\;\;
\varkappa=\varkappa^{[\ell]}=\frac{3\overline{Q}^{[\ell]}}{2\ell A_s ({\rm k}T)^3},\quad 
{\rm K}^{[\ell]}(\varkappa)=\varkappa^2+\left(\frac{2\pi^2}{3(\ell+1)}\right)^3>\varkappa^2
\geqslant 0,
\label{500_7} \\
&&
\mbox{that is }\;\,
\phi^{[\ell]}\left(\overline{Q}^{[\ell]},T\right)\equiv\phi^{[\ell]}(\varkappa)=
\left[\varkappa+\sqrt{{\rm K}^{[\ell]}(\varkappa)}\right]^{1/3}+
\left[\varkappa-\sqrt{{\rm K}^{[\ell]}(\varkappa)}\right]^{1/3}\gtrless 0,\;\mbox{ for }\;
\overline{Q}^{[\ell]}\gtrless 0,  
\label{500_8} 
\eeas
as unique real root for any $\ell\geqslant 1$. Setting here $\ell=1$ recovers \eqref{500_1}, 
whereas for $\ell\to+\infty$, unlike \eqref{500_2}, it follows that: 
\beas
&&
\phi^{[\ell]}(\varkappa)\stackunder{\ell\to +\infty}{\longrightarrow}
\left[2\varkappa^{[\ell]}\right]^{1/3}\to 0, \;\;\mbox{ that means }\;\, 
\mu^{[\ell]}\left(\overline{Q}^{[\ell]},T\right)\stackunder{\ell\to +\infty}{\longrightarrow}
hc \left(\frac{3\overline{Q}^{[\ell]}}{4\pi{g}\ell}\right)^{1/3}
\stackunder{\ell\to +\infty}{\longrightarrow}+0,  
\label{500_9} 
\eeas
independently of $T$. 
With the dimensional constants $h$ and $c$ restored, this limit gives a natural 
modification (for a system with two charged components) of the limiting case 
$\varepsilon^{[\ell]}_F=cp_F \to 0$, which appears in formulas \eqref{7}, \eqref{8_0}, 
pertaining to a single-component gas of massless particles at $T=0$; this modification is 
obtained by the substitution 
$\overline{\rm n}^{[\ell]}_{-} \longrightarrow \overline{Q}^{[\ell]}$.
Thus, this limiting charged Bose gas, which arises  from the solution \eqref{500_8}, is a gas 
for which the condition $\mu_B\equiv 0$ holds.

\subsection{Massive case.} \label{sec5_2}

In what follows, both here and in Sections \ref{sec6} and \ref{sec7}, it is convenient, 
without loss of generality, to redefine $|\mu|\mapsto\mu>0$ in \eqref{10}. One just needs to 
keep in mind that the particle and antiparticle concentrations \eqref{8} in the difference 
\eqref{15} for \eqref{14}, \eqref{37}, \eqref{38}, \eqref{50} then may be interchanged, 
because this charge density $\overline{Q}^{(\eta)}(T,\mu)$ conditionally inherits the sign of 
the chemical potential $\sgn(\mu)$ in the sense of \eqref{15}, \eqref{500_1}, \eqref{500_2}, 
and vice versa \eqref{500_3}.
To prove the general formulas given above for $m \neq 0$, it suffices to change the order of 
integration in the last term of representation \eqref{42}, taking into account the functional 
dimensionlessness of integral \eqref{32}. This immediately returns the representation to the 
original expression \eqref{10}. The following elementary integrals \cite{Gr_R,Pr_Br_Mr} with 
any real ${\rm B}$ are useful for this purpose:  
\beas
&&
{\rm J}({\rm B})=
{\rm v.p.}\, \frac{1}{\pi}\int\limits^1_{-1}dx \frac{\left(1-x^2\right)^{3/2}}{x+{\rm B}}=
-{\rm B}^3+\frac 32{\rm B}+
\biggl[\theta\left({\rm B}-1\right)-\theta\left(-{\rm B}-1\right)\biggr]
\Bigl|{\rm B}^2-1\Bigr|^{3/2}\equiv -{\rm J}(-{\rm B})
\label{51} \\
&&
\equiv -{\rm B}^3+\frac 32{\rm B}+\theta\left({\rm B}^2-1\right)
\left({\rm B}^2-1\right)^{3/2}=  
\frac{\partial{\rm F}({\rm B})}{\partial{\rm B}},\;\;\mbox{ where }\;\;
\nonumber \\
&&
{\rm F}({\rm B})=\frac{1}{\pi}\int\limits^1_{-1}dx\left(1-x^2\right)^{3/2}
\ln\Bigl|x+{\rm B}\Bigr|=-\frac{{\rm B}^4}4+\frac 34{\rm B}^2-\frac 9{32}-\frac{3}8\ln 2+
\theta\left({\rm B}^2-1\right)\underbrace{{\rm F}_0({\rm B})}\equiv {\rm F}(-{\rm B}), 
\label{52} \\
&&
\mbox{with }\;\;
\theta\left({\rm B}^2-1\right)\underbrace{{\rm F}_0({\rm B})}=\theta({\rm B}^2-1)
\underbrace{\left[\frac{3}8\ln\left|{\rm B}+\left({\rm B}^2-1\right)^{1/2}\right|
-\frac{3}8{\rm B}\left({\rm B}^2-1\right)^{1/2}+
\frac{{\rm B}}4\left({\rm B}^2-1\right)^{3/2}\right]}. 
\label{52_0} 
\eeas  
By means of the properties of the analytic branches of the multivalued power 
functions of $\left({\rm B}^2-1\right)$, chosen here in the same manner as in \eqref{31}, the 
function ${\rm J}({\rm B})$ is odd, while the functions ${\rm F}({\rm B})$, 
${\rm F}_0({\rm B})$ are even. The integral \eqref{52}, along with integral representations 
\eqref{21} and \eqref{25}, transforms the respective high-temperature representations 
\eqref{41} and \eqref{28} into the low-temperature ones \eqref{42} and \eqref{29}. Then, 
setting ${\rm B}_{\pm}=\tau\pm b$ for $\tau>0$ in the second integral representation \eqref{32} 
of the function $\Phi^{(\eta)}\left(w(x)\right)$, using the identity
\beas
&&
\frac{2\tau}{\tau^2-(x+b)^2}=\frac{1}{x+{\rm B}_+}-\frac{1}{x-{\rm B}_-}, \;\; \mbox{ with }
\;\;b=\frac{\mu}m, 
\nonumber 
\eeas
changing the order of integration in the $x$-integral in \eqref{42} and utilizing \eqref{51}, 
we find for $b>0$ the following expression for this integral (in view of the equality 
$1=\theta(\mu-m)+\theta(m-\mu)$): 
\beas
&&
m^4\int\limits^\infty_0\frac{d\tau}{\left(e^{\beta\tau}+\eta\right)}
\left\{\tau(3-6b^2)-2\tau^3+\left((\tau+b)^2-1\right)^{3/2}\biggl[\theta(\mu-m)+
\theta(m-\mu)\theta\left(\tau-(1-b)\right)\biggr]
\right.
\nonumber \\
&&
\left. +\left(|\tau-b|^2-1\right)^{3/2}\biggl[\theta(\tau-b-1)-\theta(\mu-m)
\theta(b-1-\tau)\biggr]\right\}. 
\nonumber 
\eeas
The integration of $\tau$ and $-2\tau^3$ in the curly brackets, invoking \eqref{43} and 
\eqref{47_1}, exactly cancels the first line (first three terms) in \eqref{42}. 
Substituting further according to the arguments of the powers of order 3/2, of the 
$\theta$-functions, and of the last representation \eqref{32}, as  
$m\tau=\epsilon\to\varepsilon\pm\mu$ or $\epsilon\to\mu-\varepsilon$, we arrive at the sum of 
integrals:  
\beas
&&
\left[\theta(\mu-m)\int\limits^\infty_\mu +\,\theta(m-\mu)\int\limits^\infty_m\,\right]
\frac{d\varepsilon \left(\varepsilon^2-m^2\right)^{3/2}}{e^{\varsigma(\varepsilon-\mu)}+\eta}+
\int\limits^\infty_m\frac{d\varepsilon \left(\varepsilon^2-m^2\right)^{3/2}}
{e^{\varsigma(\varepsilon+\mu)}+\eta}-\theta(\mu-m)
\int\limits^\mu_m\frac{d\varepsilon\left(\varepsilon^2-m^2\right)^{3/2}}
{e^{\varsigma(\mu-\varepsilon)}+\eta}.
\nonumber
\eeas
Using in the last integral the identity for arbitrary $\varpi$ and $\eta=\pm 1$:
\beas
&&
\frac{1}{\varpi+\eta}+\frac{1}{\varpi^{-1}+\eta}={\eta}, 
\nonumber
\eeas
we arrive at exactly the desired integral \eqref{10} over $d\varepsilon$ 
with the addition (cf. \eqref{51}, \eqref{52}, \eqref{52_0}):
\beas
&&
-\,{\eta} \theta(\mu-m)\int\limits^\mu_m d\varepsilon\left(\varepsilon^2-m^2\right)^{3/2}=
-\,{\eta}\theta(\mu-m)\,m^4 \underbrace{
\int\limits^b_1 d{\rm B}\left({\rm B}^2-1\right)^{3/2}}=
 -\,{\eta}\theta(\mu-m)\,m^4\underbrace{{\rm F}_0(b)}, 
\label{53} 
\eeas
which exactly cancels the contribution of the $\underbrace{\mbox{second line}}$ 
($\underbrace{\mbox{second square brackets}}$) in \eqref{42}. 
Starting from the representations \eqref{25} and \eqref{29}, following the same 
path, we obviously arrive at the representations \eqref{12} and \eqref{13} 
for the case of parastatistics. 
Thus, the above universal and direct derivation of these representations 
holds for all types of the statistics mentioned and reveals their close 
relation with each other.

\section{Low-temperature expansion.} \label{sec6}

This derivation can also be converted into a low-temperature asymptotic expansion at $T\to 0$ 
by substituting the formal expansion into the integral \eqref{32} and by changing the order of 
summation and integration over $t$, despite the lack of convergence of the series in the 
entire integration region \cite{Olver} with arbitrary $w=w(x)=\beta(b+x)$ 
(hereafter $\zeta(\lambda)$ is again Riemann zeta function from \eqref{46}):
\beas
&& 
\frac{1}{t^2-w^2}=-\sum^\infty_{n=0}\frac{t^{2n}}{w^{2n+2}},\qquad  
\frac{1}{w^{2n+2}(x)}=\frac{(-1)}{\beta^{2n+2}(2n+1)!}
\left(\frac{d}{db}\right)^{2n+1}\frac{1}{(b+x)}.  
\nonumber 
\eeas 
Invoking \eqref{43}, \eqref{46}, \eqref{51}, \eqref{52}, \eqref{52_0}, \eqref{53}, and, again, 
after exact cancellation of the first line  (first three terms) in \eqref{42}, for 
${\rm k}T<m<\mu$ or $m<{\rm k}T<\mu$ this leads to the power asymptotic expansion:
\beas
&&  
\Pi^{(\eta)}(\beta,b)\sim\theta(\mu-m)\frac{A_s}3\left[\eta+2\sum^\infty_{n=1}
\frac{\zeta(2n)}{\beta^{2n}}\left(1-\frac{\delta_{\eta,1}}{2^{2n-1}}\right)
\left(\frac{d}{db}\right)^{2n}\right]m^4{\rm F}_0(b), \;\;\mbox{ or }
\label{56} \\
&& 
\Pi^{(\eta)}(T,\mu;m)\sim\theta(\mu-m)\frac{A_s}3\left[\eta+2\sum^\infty_{n=1}
({\rm k}T)^{2n}\zeta(2n)\left(1-\frac{\delta_{\eta,1}}{2^{2n-1}}\right)
\left(\frac{d}{d\mu}\right)^{2n}\right]
\int\limits^\mu_m d\varepsilon\left(\varepsilon^2-m^2\right)^{3/2}.  
\nonumber 
\eeas  
which is well known \cite{Kvs_2} only for a degenerate Fermi gas with $\eta=1$ as an expansion 
of the first (``electronic'') term in \eqref{10} (and similarly in \eqref{15}), since the 
second (``positronic'') term yields an exponentially small (Boltzmann) contribution 
$\propto e^{-\varsigma\epsilon_+}$ with $\epsilon_+\equiv m+\mu$ for $\mu>0$. 
For ${\rm k}T<\mu<m$ or $\mu<{\rm k}T<m$, these first terms in \eqref{10}, \eqref{15} will 
themselves likewise be exponentially suppressed as $\propto e^{-\varsigma\epsilon_-}$, with  
$\epsilon_-\equiv m-\mu=-\mu_{\rm NR}>0$ for the non-relativistic chemical potential 
$\mu_{\rm NR}<0$. The corresponding bosonic series in powers of exponential functions are 
given in \cite{HW_3}.  

Nevertheless, for $m=0$ the expansions \eqref{56} terminate and, surprisingly, yield the 
exact expression \eqref{47_0} as the ultrarelativistic limit of \eqref{41} for a gas with 
{\sl both} charged components. This implies that the relativistic charged gases of both 
statistics have only a mutual thermodynamic equilibrium state of their particles and 
antiparticles together (also in the presence of compensating charge). 
For parastatistics, the replacement \eqref{12} also maps \eqref{56} onto an expression that 
coincides, in the limit $m=0$, with \eqref{500_4}:
\beas 
&& 
\Pi^{[\ell]}(T,\mu;m)\sim\theta(\mu-m)\frac{A_s}3\left[\ell+2\sum^\infty_{n=1}
({\rm k}T)^{2n}\zeta(2n)\left(1-\frac{1}{(\ell+1)^{2n-1}}\right)  
\left(\frac{d}{d\mu}\right)^{2n}\right]
\int\limits^\mu_m d\varepsilon\left(\varepsilon^2-m^2\right)^{3/2}.  
\label{56_0} 
\eeas 
The formulas \eqref{14}, \eqref{18}, applied to expansions \eqref{56}, \eqref{56_0}, yield 
respective expansions for the corresponding thermodynamic quantities 
$\sigma^{(\eta),[\ell]}(T,\mu)$, $\overline{Q}^{(\eta),[\ell]}(T,\mu)$, 
$u^{(\eta),[\ell]}(T,\mu)$, ${\rm w}^{(\eta),[\ell]}(T,\mu)$. 

\section{High-temperature expansion.} \label{sec7}

\begin{figure}[htb]
\centering
\includegraphics[width=\linewidth]{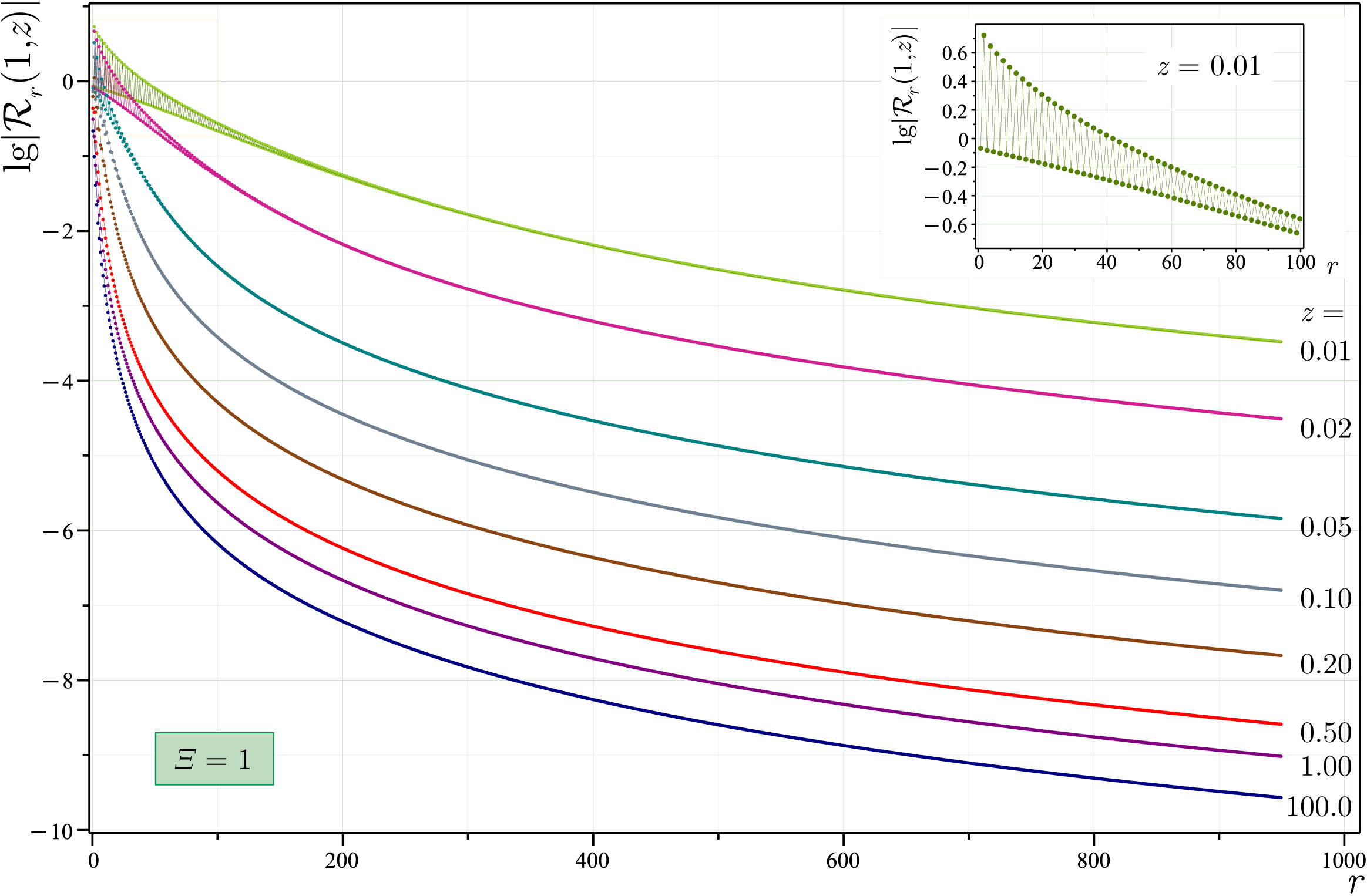}
\caption{(Color online) Convergence rate of the Leibniz series \eqref{58_1} for the bosonic 
case at $\Xi=1$ shown as $\lg|\mathcal{R}_r(1,z)|$ vs.\ $r$ for 
$z \in \{0.01, 0.02, 0.05, 0.10, 0.20, 0.50, 1.00, 100\}$. The relative error is defined as
$\mathcal{R}_r(\Xi,z)=B_{r+1}(\Xi,z)\left[\sum_{k=1}^rB_k(\Xi,z)\right]^{-1}$ where 
$B_r(\Xi,z)=(-1)^r \Xi^{2r} \zeta(2r+1)\overline{Y}_r(z)$; the series remainder $R_r$ 
satisfies $|R_r| \le |B_{r+1}|$. 
The convergence of \eqref{58_1} accelerates rapidly as $\Xi$ decreases (e.g., 
$|\mathcal{R}_r(\Xi,0.1)| < 10^{-10}$ for $\Xi \lesssim 0.99$ and $r \lesssim 800$), but 
significantly slows down as $\Xi \to 1$, especially for small $z$. Detailed numerical analysis 
indicates that the shown curves represent the upper limits of $\lg|\mathcal{R}_r(\Xi,z)|$ for 
all $\Xi \le 1$ and $z \ge 0.01$. For $z > 20\text{--}30$, the curves approach each other, 
merging at $z \sim 100$. The inset zooms on the region $r \le 100$ for $z=0.01$, 
highlighting a ``sawtooth'' oscillatory structure (due to the alternating character of series) 
that persists for all $r$ with a rapidly decaying amplitude. 
  }
\label{Fig:R}
\end{figure}

We start our analysis of the high-temperature cases $0<\mu<m<{\rm k}T$ and $m<\mu<{\rm k}T$, 
following \cite{Bln_Rd,Bl_DB_Nd}, by using the representation \eqref{41}. 
Expanding $\Psi_{(\eta)}\left(w(x)\right)$ with $w(x)=\phi+\beta x$ into a Taylor series and 
integrating it term by term with respect to $x$, with the aid of \cite{VTF_1,Gr_R,Pr_Br_Mr} we 
find the contribution of the dimensionless integral to the pressure \eqref{41}, previously 
given only for $\eta=1$ in \cite{Bln_Rd}, as:
\beas
&& 
\frac{\eta}{2\pi}\int\limits^1_{-1} dx\left(1-x^2\right)^{3/2}\Psi_{(\eta)}\left(w(x)\right)
\equiv {\cal I}_{(\eta)}(\beta,\phi)=
\eta\frac{3}8\sum^\infty_{k=0}\left(\frac{\beta}2\right)^{2k}
\frac{\Psi^{(2k)}_{(\eta)}(\phi)}{k!(k+2)!},\;\mbox{ for }\;\beta=\frac{m}{{\rm k}T},\quad
\phi=\frac{\mu}{{\rm k}T},
\label{57} \\
&&  
\mbox{with }\;\;
\Psi^{(2k)}_{(\eta)}(\phi)=\frac{(-1)^k}{(2\pi)^{2k}}\left[
\psi^{(2k)}\left(1-\frac{\delta_{\eta,1}}2+\frac{i\phi}{2\pi}\right)+
\psi^{(2k)}\left(1-\frac{\delta_{\eta,1}}2-\frac{i\phi}{2\pi}\right)\right], \;\;\mbox{ i.e.,}
\nonumber \\
&& 
\Psi^{(2k)}_{(\eta)}(\phi)=\sum^\infty_{n=0}\frac{\phi^n}{n!}\Psi^{(2k+n)}_{(\eta)}(0)=
\frac{(-1)^k}{(2\pi)^{2k}}\sum^\infty_{l=0}\frac{(-1)^l}{(2\pi)^{2l}}\frac{\phi^{2l}}{(2l)!}
2\psi^{(2k+2l)}\left(1-\frac{\delta_{\eta,1}}2\right). 
\nonumber 
\eeas   
By means of \cite{VTF_1}: $\,\psi(1)=-\gamma_\ni\,$, 
$\psi\left(1/2\right)=-\gamma_\ni-2\ln 2\,$, whereas for integer $n\geqslant 1$: 
$\psi^{(n)}(1)=(-1)^{n+1}n!\zeta(n+1)$ and  
$\psi^{(n)}\left(1/2\right)=\psi^{(n)}(1)\left[2^{n+1}-1\right]$, then for $n=2l$, by changing 
the order of summations for $l=r-k\geqslant 0$: 
\beas
&& 
{\cal I}_{(\eta)}(\beta,\phi)=
\frac{3}8\left(1-2\delta_{\eta,1}\right)\left(\gamma_\ni+\delta_{\eta,1} 2\ln 2\right)
\label{58} \\
&&  
+\frac{3}4\sum^\infty_{r=1}
\frac{(-1)^r}{(2\pi{\rm k}T)^{2r}}\zeta(2r+1)\left[1-\delta_{\eta,1}2^{2r+1}\right]
\sum^r_{k=0}\frac{(2r)!\,m^{2k}\mu^{2r-2k}}{2^{2k}(2r-2k)!k!(k+2)!}.
\nonumber
\eeas 
Equality \eqref{57}, in fact, defines an expansion solely in powers of the mass $m$. 
Equality \eqref{58} for both statistics is a high-temperature expansion in inverse powers of 
${\rm k}T$, which can be written in the following two equivalent forms convenient for the 
subsequent differentiation in \eqref{65}--\eqref{68} below (noting that 
$1-2\delta_{\eta,1}\equiv -\eta$): 
\beas
&&  
{\cal I}_{(\eta)}(\beta,\phi)= -\eta\frac{3}8\left(\gamma_\ni+\delta_{\eta,1} 2\ln 2\right)+
\frac{3}8\sum^\infty_{r=1}(-1)^r \left(\overline{\phi}\right)^{2r}\zeta(2r+1)
\left[1-\delta_{\eta,1}2^{2r+1}\right]{Y}_{r}(z),  \;\mbox{ or with}
\label{59} \\ 
&& 
(-1)^r\left(\overline{\phi}\right)^{2r}\zeta(2r+1)\left[1-\delta_{\eta,1}2^{2r+1}\right]
{Y}_{r}(z) \equiv 
(-1)^r\left(\overline{\beta}\right)^{2r}\zeta(2r+1)\left[1-\delta_{\eta,1}2^{2r+1}\right]
\Upsilon_{r}(b), 
\label{63} \\
&& 
\mbox{where, for }\;
\overline{\phi}=\frac{\phi}{2\pi},\quad \overline{\beta}=\frac{\beta}{2\pi},\quad 
z=\frac{m}{\mu}=\frac{1}{b}=\frac{\beta}{\phi}, \quad 
z,b\geqslant 0, \;\;\mbox{ from \cite{VTF_1,Pr_Br_Mr}, one has for}
\nonumber \\ 
&& 
{Y}_r(z)\equiv\sum^r_{k=0}\frac{2\,(2r)!\,\left(z/2\right)^{2k}}{(2r-2k)!k!(k+2)!},\qquad  
\Upsilon_r(b)\equiv b^{2r}\,{Y}_r\left(\frac{1}{b}\right)=
\sum^r_{k=0}\frac{(2r)!\,b^{2r-2k} 2^{1-2k}}{(2r-2k)!k!(k+2)!},\;\; \mbox{ that}
\label{61} \\
&& 
{Y}_r(z)={}_2F_1\left(-r,\frac{1}2-r;3;z^2\right)=
(1+z)^{2r}{}_2F_1\left(-2r,\frac{5}2;5;\frac{2z}{z+1}\right), \quad {Y}_r(0)=1,
\label{63_1} \\
&& 
\Upsilon_r(b)=\frac{2\Gamma(r+1/2)}{\Gamma(r+3)\sqrt{\pi}}\,
{}_2F_1\left(-r,-2-r;\frac{1}2;b^2\right), \quad 
\Upsilon_r(0)\equiv \frac{2\Gamma(r+1/2)}{\Gamma(r+3)\sqrt{\pi}}\,
\stackunder{r\to\infty}{\longrightarrow}\,\frac{2}{r^{5/2}\sqrt{\pi}}, \quad 
\label{63_2} \\
&&  
{Y}_r(1)=\Upsilon_r(1)=\frac{2^{2r+5}\Gamma(2r+5/2)}{\Gamma(2r+5)\sqrt{\pi}}
\stackunder{r\to\infty}{\longrightarrow}\frac{2^{2r+5/2}}{r^{5/2}\sqrt{\pi}}. 
\label{63_0} 
\eeas
The quadratic transformation, analytical continuation and asymptotic properties of 
Gauss hypergeometric function ${}_2F_1$ from \cite{VTF_1} \# 2.11.(17), \# 2.1.4.(17), 
\# 2.3.(14) used here, provide also that\footnote{The expansion for 
${\cal I}_{(\eta)}(\beta,\phi)$ \eqref{59} in the form \eqref{63}, \eqref{63_2} was obtained 
in \cite{HW_3}, \# (42) only for bosonic case $\eta=-1$ at $|\mu|<m$.}   
\beas
&&  
\overline{Y}_r(z)\equiv\frac{{Y}_r(z)}{(1+z)^{2r}}=
\frac{\Upsilon_r(b)}{(1+b)^{2r}}\equiv\overline{\Upsilon}_r(b)=
{}_2F_1\left(-2r,\frac{5}2;5;\frac{2}{1+b}\right)
\stackunder{r\gg 1}{\longrightarrow}\frac{(1+b)^{5/2}}{r^{5/2}\sqrt{\pi}}. 
\label{58_2} 
\eeas
From \eqref{59}, \eqref{63_1}, \eqref{58_2} (cf. Appendix \ref{sec10}), it is clear that this 
Leibniz power series \eqref{59} or \eqref{63} is actually a power series in 
$\left(\overline{\beta}+\overline{\phi}\right)^{2r}$, and converges up to the boundary 
irrespective of the parameter ratio $z = m/\mu$, for $m+\mu<2\pi{\rm k}T$. 
The convergence region for bosons is $0\leqslant\Xi=(1+z)\overline{\phi}=(1+b)\overline{\beta} 
\equiv\overline{\beta}+\overline{\phi}\leqslant 1$ for both degenerate $0\leqslant z<1$ and 
non-degenerate $z>1$ cases. It is quite consistent with the introduction of 
parastatistics with the help of \eqref{2}, \eqref{12}, \eqref{13}, \eqref{24}, \eqref{24_0}, 
\eqref{28}. Then \eqref{58}, \eqref{59} or \eqref{63}  recasts to 
\beas
&&  
{\cal I}_{(\eta)}(\Xi,z)=  
-\eta\frac{3}8\left(\gamma_\ni+\delta_{\eta,1} 2\ln 2\right)+
\frac{3}8\sum^\infty_{r=1}(-1)^r\,\Xi^{2r}\zeta(2r+1)
\left[1-\delta_{\eta,1}2^{2r+1}\right]\overline{Y}_r(z),   
\label{58_1} \\
&& 
\mbox{while, for parastatistics: }\;\; 
\frac{1}{2\pi}\int\limits^1_{-1}dx\left(1-x^2\right)^{3/2}\Psi_{[\ell]}\left(w(x)\right)\equiv 
{\cal I}_{[\ell]}(\Xi,z), 
\label{60_0} \\
&& 
{\cal I}_{[\ell]}(\Xi,z)=-\,\frac{3}8\left[\ell\gamma_\ni+(\ell+1)\ln(\ell+1)\right]+
\frac{3}8\sum^\infty_{r=1}(-1)^r\,\Xi^{2r}\zeta(2r+1)
\left[1-(\ell+1)^{2r+1}\right]\overline{Y}_r(z).  
\label{60_L} 
\eeas 
So, for fermions, the convergence radius in $\Xi$ is half that for bosons, and for 
parastatistics it is $(\ell+1)$ times smaller than for bosons. In any case, the absolute value 
of the entire remainder $|R_r|$ of the Leibniz series \eqref{58_1} or \eqref{60_L} does not 
exceed its first $(r+1)$-th term. 
Convergence up to the boundary $\Xi=1$ for $z>0$, $b\geqslant 0$ is ensured by the decrising 
$r^{-5/2}$ as $r\to\infty$ of \eqref{58_2}, \eqref{62} in \eqref{58_1}, but it slows down 
rapidly for $z<1$ (see Fig.~\ref{Fig:R}). 
This decrising guarantees such a convergence also for the first derivatives $\sigma^{(\eta)}$, 
$\overline{Q}^{(\eta)}$, ${\rm w}^{(\eta)}$ \eqref{14}, \eqref{18} (and even for the second 
ones), nevertheless it disappears due to \eqref{63_1} for $z=0$ (i.e., $m=0$), 
where the exact representations \eqref{47_0}--\eqref{50} hold. 

\begin{figure}[htb]
\centering
\includegraphics[width=0.90\linewidth]{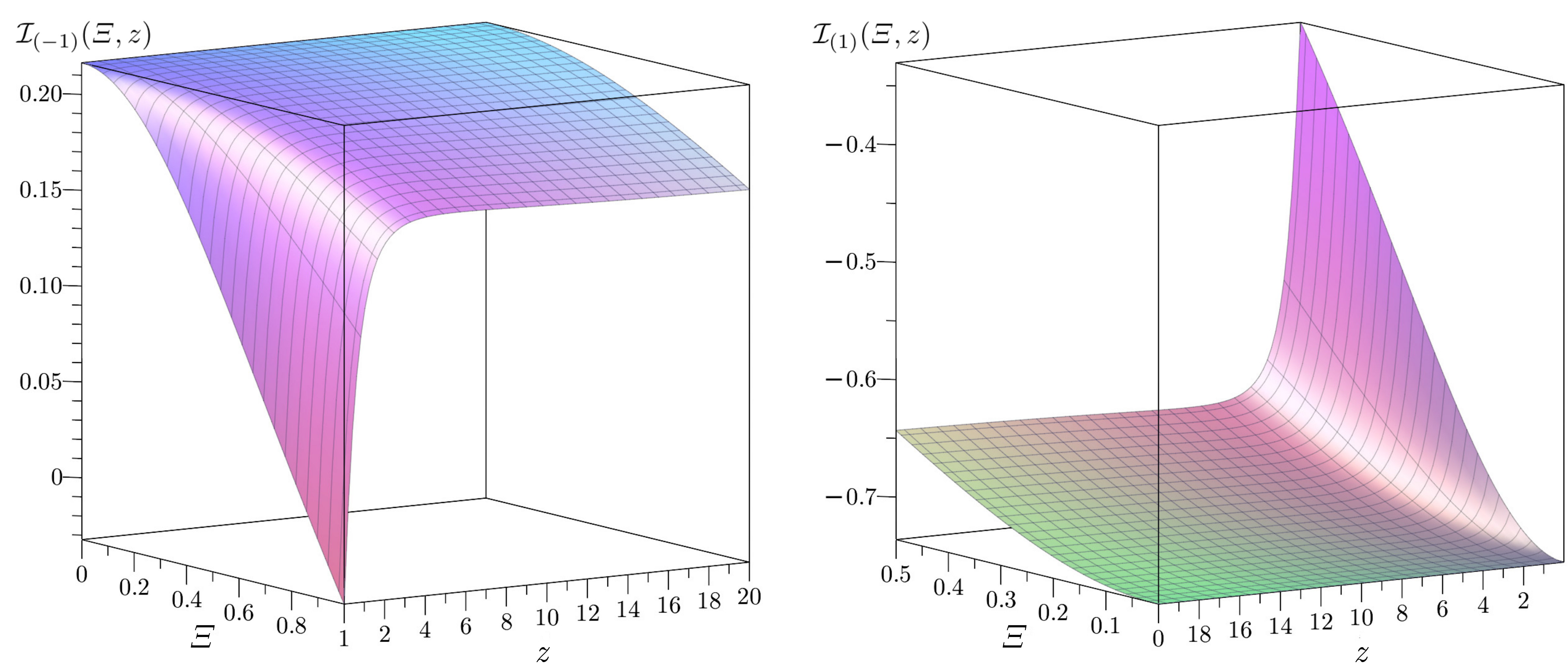}
\caption{(Color online) Functions $\mathcal{I}_{(-1)}(\Xi,z)$ (left panel) and 
$\mathcal{I}_{(1)}(\Xi,z)$ (right panel) evaluated as partial sums of the series \eqref{58_1} 
for $\Xi\in[0,1]$ and $\Xi\in[0,0.5]$, respectively, and for $z\in[0.01,20]$ in both cases. 
The fermionic figure is rotated $180^\circ$ around the vertical axis compared to the bosonic 
one, so the directions on the horizontal axes are inverted. 
  }
\label{Fig:I_eta}
\end{figure}

\begin{figure}[htb]
\centering
\includegraphics[width=0.7\linewidth]{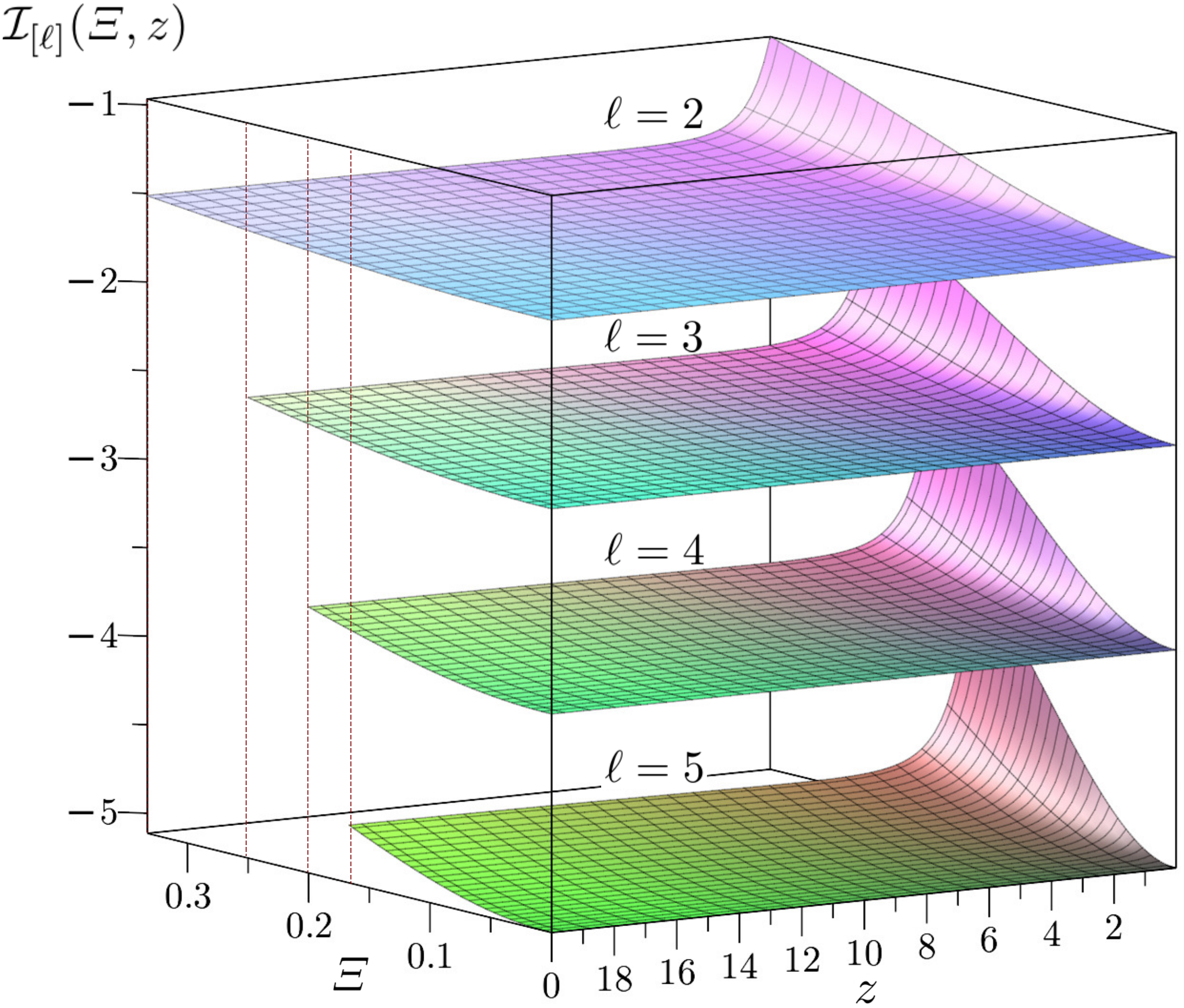}
\caption{(Color online) The functions $\mathcal{I}_{[\ell]}(\Xi,z)$ for $\ell=2,3,4,5$
calculated as partial sums of the series \eqref{60_0} for $\Xi\in[0,\Xi_\ell]$ and 
$z\in[0.01,20]$. In the frame with axes similar to fermionic one on the previous 
Fig.\,\protect\ref{Fig:I_eta}, the thin vertical dashed lines indicate the radii of 
convergence $\Xi_\ell=1/(\ell+1)$. A similar pattern continues for larger $\ell$, where each 
surface roughly exhibits a fermion-like behavior (cf.\ Fig.\,\protect\ref{Fig:I_eta}, right 
panel).
     } 
\label{Fig:Para}
\end{figure}

\begin{figure}[htb]
\centering
  \includegraphics[width=\linewidth]{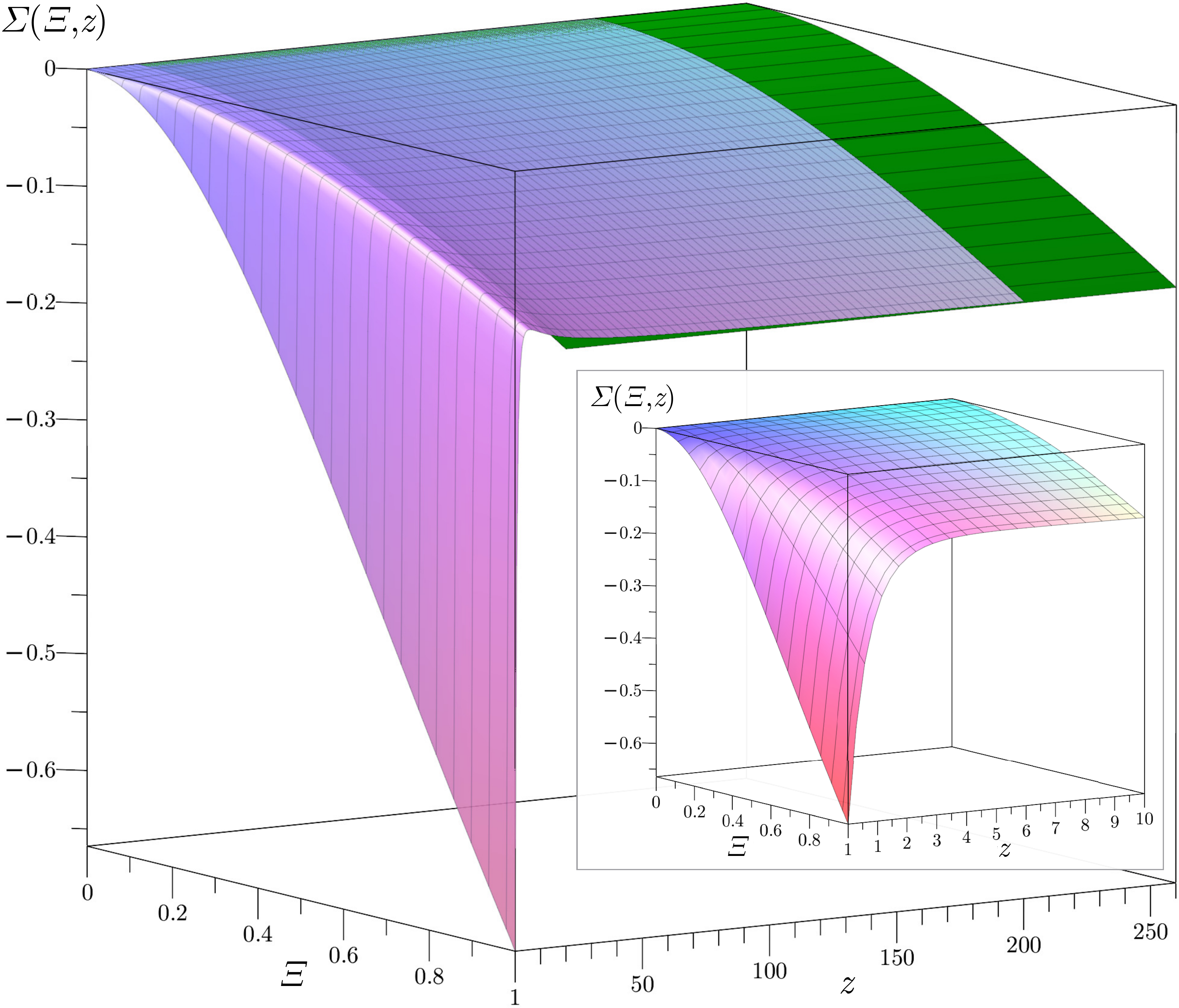}
  \caption{(Color online) Profile of the function $\Sigma(\Xi,z)=\sum_{r=1}^\infty B_r(\Xi,z)$ 
and its asymptotic limit $\Sigma^{(\text{as})}(\Xi,z)$ for the bosonic case. The term 
$B_r(\Xi,z)$ is defined in the caption to Fig.\,\protect\ref{Fig:R}, while its asymptotic form 
is obtained by the replacement $\overline{Y}_r \to \overline{Y}^{(\text{as})}_r$; see 
\protect\eqref{58_1} and \protect\eqref{62_0}. The surface $\Sigma(\Xi,z)$ is shown for
$\Xi \in [0,1]$ and $z \in [0.01, 200]$, while its asymptotic sheet, 
$\Sigma^{(\text{as})}(\Xi,z) < \Sigma(\Xi,z)$, is plotted for $z \geqslant 20$. 
The inset focuses on $z \leqslant 10$, where a smooth profile at $\Xi \in [0,1]$ and 
$0.01 \leqslant z$ is ensured by high-precision arithmetic and a large number of summation 
terms. 
 }
\label{Fig:Sigma}
\end{figure}

A careful numerical analysis of these dimensionless non-elementary functions is in order. 
Their behavior is depicted in Fig.~\ref{Fig:I_eta} for ${\cal I}_{(\eta)}(\Xi,z)$ and in  
Fig.~\ref{Fig:Para} for ${\cal I}_{[\ell]}(\Xi,z)$, exhibiting clear structural similarities 
across different statistics.  
Evaluating the corresponding sum near $z \ll 1$ (which corresponds to $m\ll\mu$) strictly 
requires high-precision computations, as demonstrated for the bosonic case in 
Fig.~\ref{Fig:Sigma} using two surfaces and a zoomed-in view.
It exhibits a highly non-smooth behavior within the domain $0\leqslant \Xi \leqslant 1$ and 
$0.01\leqslant z<1$. 

For the densities of entropy, charge and enthalpy \eqref{14}, \eqref{17}, \eqref{18} in 
the region $0<\Xi\leqslant 1$, i.e.\ $m+|\mu|\leqslant 2\pi{\rm k}T$ we find the following 
high-temperature expansions utilizing \eqref{59}, \eqref{63}: 
\beas
&& 
T\sigma^{(\eta)}(T,\mu)=
-\beta\left(\frac{\partial}{\partial\beta}\Pi^{(\eta)}(\beta,b)\right)_{b}=\frac{A_s}3\Biggl\{
\left[(8-\delta_{\eta,1})\frac{\pi^4}{15}({\rm k}T)^4+
(2-\delta_{\eta,1})\pi^2\mu^2({\rm k}T)^2\right]
\label{65} \\
&& 
-(2-\delta_{\eta,1})m^2\frac{\pi^2}2({\rm k}T)^2+
\delta_{-\eta,1}\theta(m-|\mu|)\pi{\rm k}T\left(m^2-\mu^2\right)^{3/2}+
\eta\frac{3}{8}m^4
\nonumber  \\
&& 
\left. -\frac{3}{8}m^4\sum^\infty_{r=1}(-1)^r\left(\overline{\beta}\right)^{2r}
\zeta(2r+1)\left[1-\delta_{\eta,1}2^{2r+1}\right]2r\Upsilon_{r}(b)\right\},\;\;
\nonumber 
\eeas     
where, in view of \eqref{57}, \eqref{59}, \eqref{63}, \eqref{58_2}, the contribution of the 
last infinite sum can be transformed to 
\beas
&& 
-\frac{3}{8}m^4\sum^\infty_{r=1}(-1)^r\,\Xi^{2r}
\zeta(2r+1)\left[1-\delta_{\eta,1}2^{2r+1}\right]2r\,\overline{\Upsilon}_{r}(b); 
\nonumber \\
&& 
\mu\overline{Q}^{(\eta)}(T,\mu)=b\left(\frac{\partial}{\partial b}
\Pi^{(\eta)}(\beta,b)\right)_{\beta}=\frac{A_s}3\Biggl\{
\biggl[(2-\delta_{\eta,1})\pi^2({\rm k}T)^2\mu^2+\eta\mu^4\biggr]
\label{67} \\ 
&& 
-\eta\frac{3}2 m^2\mu^2-
\delta_{-\eta,1}\theta(m-|\mu|)3\pi{\rm k}T\mu^2\left(m^2-\mu^2\right)^{1/2}
\nonumber \\
&& 
\left. +\frac{3}{8}m^4\sum^\infty_{r=1}(-1)^r\left(\overline{\beta}\right)^{2r}
\zeta(2r+1)\left[1-\delta_{\eta,1}2^{2r+1}\right]
b\frac{\partial}{\partial b}\Upsilon_{r}(b)\right\},\;\;\mbox{ for }\;\;
b\frac{\partial}{\partial b}\equiv -z\frac{\partial}{\partial z}, \quad bz\equiv 1, 
\;\;\mbox{ with}
\nonumber \\
&& 
b\frac{\partial}{\partial b}\Upsilon_{r}(b)=
\frac{8r\Gamma(r+1/2)b^2}{\Gamma(r+2)\sqrt{\pi}}{}_2F_1\left(1-r,-1-r;\frac{3}2;b^2\right)
=-z\frac{\partial}{\partial z}\frac{Y_r(z)}{z^{2r}}=
\frac{2r}{z^{2r}}{}_2F_1\left(1-r,\frac{1}2-r;3;z^2\right),
\nonumber 
\eeas
then contribution of the last sum here takes the form
\beas
&& 
+\frac{3}{8}m^4\sum^\infty_{r=1}(-1)^r\,\Xi^{2r}\zeta(2r+1)
\left[1-\delta_{\eta,1}2^{2r+1}\right]\frac{2r}{(1+z)}\,
{}_2F_1\left(1-2r,\frac{5}2;5;\frac{2z}{1+z}\right); 
\nonumber \\
&& 
{\rm w}^{(\eta)}(T,\mu)=-z\left(\frac{\partial}{\partial z}\Pi^{(\eta)}(z,\phi)\right)_{\phi}=
\frac{A_s}3\Biggl\{\left[(8-\delta_{\eta,1})\frac{\pi^4}{15}({\rm k}T)^4+
(2-\delta_{\eta,1})2\pi^2\mu^2({\rm k}T)^2+\eta\mu^4\right]
\label{68}  \\ 
&&  
-m^2\left[(2-\delta_{\eta,1})\frac{\pi^2}2 ({\rm k}T)^2+\eta\frac{3}2\mu^2\right]+
\delta_{-\eta,1}\theta(m-|\mu|){\rm k}T \left(m^2-\mu^2\right)^{1/2}\left(m^2-4\mu^2\right)
\nonumber \\
&& 
\left.  +\eta\frac{3}{8} m^4-\frac{3}{8}m^4\sum^\infty_{r=1}(-1)^r
\left(\overline{\phi}\right)^{2r}\zeta(2r+1)\left[1-\delta_{\eta,1}2^{2r+1}\right]
z\frac{\partial}{\partial z}{Y}_{r}(z)\right\}, \;\;\mbox{ with}
\nonumber \\ 
&& 
z\frac{\partial}{\partial z}{Y}_{r}(z)=
\frac{r(2r-1)z^2}3 {}_2F_1\left(1-r,\frac{3}2-r;4;z^2\right),
\nonumber 
\eeas
which for the contribution of the last sum here yields   
\beas
&&
-\frac{3}{8}m^4\sum^\infty_{r=1}(-1)^r\,\Xi^{2r}\zeta(2r+1)
\left[1-\delta_{\eta,1}2^{2r+1}\right]\frac{r(2r-1)}3\left(\frac{z}{1+z}\right)^2 
{}_2F_1\left(2-2r,\frac{7}2;7;\frac{2z}{1+z}\right). 
\nonumber
\eeas
So the derivatives of the finite sums \eqref{61} can be written explicitly by using 
\cite{VTF_1} \# 2.1.2.(7), (8) and \# 2.11.(17).  

The general representations obtained here can be naturally classified according to various 
hierarchies of three independent scales: $m$, $\mu$, and $kT$ (where the notation 
$\oplus\; O\left(e^{-\varsigma\epsilon}\right)$ signifies a sum of contributions of this order  
with more slowly varying smooth coefficients):
\beas
&&  
\left\{\begin{array}{cccc} 
\displaystyle {\rm k}T<\mu<m,&\;\mbox{ or }\;\mu<{\rm k}T< m: & \;  
\mbox { \eqref{10} }\longrightarrow \; \oplus\;O\left(e^{-\varsigma\epsilon_-}\right) 
\oplus\;O\left(e^{-\varsigma\epsilon_+}\right),&\;\;\epsilon_\pm=m \pm\mu>{\rm k}T, \\ 
\displaystyle {\rm k}T< m<\mu, & \;\mbox{ or }\;m <{\rm k}T<\mu: & \;
\mbox { \eqref{42} } \longrightarrow \mbox { \eqref{56}}\;
\oplus\;O\left(e^{-\varsigma\epsilon_+}\right), 
&\;\; \epsilon_+=m+\mu>{\rm k}T ;   \\
\displaystyle \mu<m <{\rm k}T, & \;\mbox{ or }\;m<\mu<{\rm k}T,\;\;&0\leqslant\Xi\leqslant 1: 
\;\mbox { \eqref{41}} \longrightarrow  \mbox{\eqref{58}}= & \mbox{\eqref{59} = \eqref{63} = 
\eqref{58_1}}.  
\end{array} \right. 
\label{64} 
\eeas  
Here both cases in the first line correspond to non-relativistic non-degenerate Boltzmann 
gases of charged components with the corresponding factors $e^{-\varsigma\epsilon_\mp}$ 
(directly follow from \eqref{10}), whereas the first case can pertain to a single charged 
component undergoing Bose condensation in the standard non-relativistic manner 
\cite{Kvs_2,HW_2,HW_3,Anch} for non-relativistic chemical potential $\mu_{\rm NR}$ with 
$\epsilon_-=m-\mu= -\mu_{\rm NR}\to +0$. 
Both cases in the second line describe one of the 
degenerate charged components of these relativistic or non-relativistic gases in the regime 
\eqref{56}, while the other component remains in the Boltzmann regime. 
Then, the general representation \eqref{42} is well-suited for deriving the low-temperature 
asymptotic expansions \eqref{56}, \eqref{56_0}. Conversely, both cases in the third line 
correspond to noticeably relativistic degenerate or non-degenerate gases, where the general 
representations \eqref{41}, \eqref{28} directly yield the high-temperature expansions 
\eqref{58_1}, \eqref{60_L}. 

\section{Discussion and Conclusions.} \label{sec8}
\subsection{\bf General Remarks.} \label{sec8_A}
The dual nature of the chemical potential $\mu$ in the grand canonical ensemble -- acting, on 
the one hand, as a characteristic of an external thermostat (similar to temperature $T$) 
\cite{Kvs_2} and, on the other hand, as an intrinsic property of the system determined by the 
charges of its constituent particles \cite{W_Ksm,Grb_Rb_1} (cf. \eqref{8_nu} below) -- makes 
it possible to extend the permissible range within which $\mu$ can be defined as an 
independent variable also for Bose gases \cite{W_Ksm} in the state of thermodynamic 
equilibrium.

Employing two independent universal methods we have presented a new class of exact analytical 
representations for the state functions of relativistic ideal quantum gases of particles and 
antiparticles, obeying Fermi, Bose, and parastatistics under thermodynamic equilibrium either 
with a radiation field or among different constituent species, and have established close connections 
between them. The representations similar to those established previously only for Fermi gases 
\cite{Bln_Rd,Bl_DB_Nd}, were established here as \eqref{23}, \eqref{24}, \eqref{41}, 
\eqref{28}, and \eqref{56}, \eqref{56_0} also for charged Bose- and parastatistics gases;     
and vice versa: the expansion analogous to that previously known for the Bose gas \cite{HW_3} 
is shown to hold in the form of \eqref{57}--\eqref{63}, \eqref{58_1}, and \eqref{60_0} for the 
pressure of Fermi and parastatistics gases.

The new integral representations for pressure are also given here in \eqref{21}, \eqref{32}, 
\eqref{42}, and \eqref{25}, \eqref{29}. Corresponding representations for the density of 
entropy, enthalpy, charge and energy are given in \eqref{33}--\eqref{40} and 
\eqref{65}--\eqref{68}. 
Moreover, it is shown how the representations for Fermi and parastatistics gases can be 
constructed by relations \eqref{12}, \eqref{13}, \eqref{16_0}, \eqref{24} via bosonic 
representations for the extended region of $\mu$ where $|\mu|>m$.  
Unlike \cite{Bln_Rd,Bl_DB_Nd}, we found a finite convergence radius of the high-temperature  
expansions \eqref{58_1}, \eqref{60_L} as 
$0\leqslant\Xi\equiv (m+|\mu|)/(2\pi{\rm k}T)\leqslant 1$ for bosonic case, which becomes 
smaller for the Fermi and parastatistics cases. 
In fact this is clear from the beginning due to the presence of $\ln\beta$ in the 
representation \eqref{41} and its absence in \eqref{42}. 

Because the relativistic particles and antiparticles of a fermion-antifermion or 
boson-antiboson ideal gas are excitations of the same corresponding second-quantized local 
field $\varphi(x)$ (e.g. spinor or scalar, respectively), this field linearly depends on 
the corresponding creation ${\rm a}^\dagger(\q)$, ${\rm b}^\dagger(\q)$ and annihilation  
${\rm a}(\q)$, ${\rm b}(\q)$ operators. Their statistical averaging \cite{Hak,Jost,Anch}, 
in turn defines the above average occupation numbers \eqref{1}, \eqref{3} and concentrations 
\eqref{15}, e.g. like
\beas
&&
\varphi(x)=\int\frac{d^3{\rm q}}{(2\pi)^32\varepsilon(\q)}\left[{\rm a}(\q)e^{-i(qx)}+
{\rm b}^\dagger(\q)e^{i(qx)}\right],\;\; \mbox{ with }\;\; 
\left .\begin{array}{c}\MMV{{\rm a}^\dagger(\q){\rm a}(\q)}_{T,\mu}\\
\MMV{{\rm b}^\dagger(\q){\rm b}(\q)}_{T,\mu}\end{array}\right\}
=V~2\varepsilon(\q)~n_T^{(-1)}\left(\varepsilon(\q)\mp \mu\right), 
\label{D_1} 
\eeas
where $(qx)=q^{\nu}x_{\nu}$, $q^0=\varepsilon(\q)$, for boson scalar fields and similarly for 
fermion field with $n_T^{(+1)}\left(\varepsilon(\q)\mp\mu\right)$ from \eqref{1}. 
It is therefore not surprising that the asymptotic expansions \eqref{56} and \eqref{56_0} 
(along with their derivatives) reflect this fact, restoring at $m=0$ the exact 
ultrarelativistic expressions \eqref{47_0} and \eqref{500_4} for the gas of both charged 
components taken together.  
This means also that the thermodynamic equilibrium of an ideal gas of charged relativistic 
particles necessarily entails the coexistence of particles and antiparticles of both charge 
signs, even if only in exponentially small relative abundances.
Thus, only the difference between their average occupation numbers \eqref{D_1} and the 
corresponding conserved difference \eqref{15} between their concentrations possess a rigorous 
meaning of physical observables; this is because only these quantities exhibit a definite 
negative $C$-parity under the charge-conjugation operation $\vec{\rm C}$, which acts on the 
field and on the operators as $\vec{\rm C}\varphi(x)\vec{\rm C}^{-1}=\varphi^\dagger(x)$, 
$\vec{\rm C}{\rm a}(\q)\vec{\rm C}^{-1}={\rm b}(\q)$. So the derivative with respect to $\mu$ 
in \eqref{14}, \eqref{16_1} transforms the $C$-even pressure into the $C$-odd charge density, 
and so on. 

At the same time, it is well known for these fields \cite{Hak,Jost}, that the local 
distribution of charge density as zeroth component of corresponding locally conserved 
(electric) current, together with the average charge density 
$\overline{Q}^{(\eta)}(T,\mu)$ \eqref{14}, \eqref{15}, are not positive-definite quantities. 
Evaluating the integrals in \eqref{10}, \eqref{15}, \eqref{16_1} in the sense of the Cauchy 
principal value \cite{Guess} according to \eqref{43} mathematically implies the symmetric 
exclusion of an infinitesimal neighborhood around the pole $\epsilon=\varepsilon-|\mu|=0$, 
which corresponds to the point of formal ``condensation'' of e.g. antibosons (with  
$-\mu^{(-1)}_+=\mu^{(-1)}_-=\mu<-m<0<m$ in \eqref{1}), where $|n_T^{(-1)}(\epsilon)|\to\infty$ 
at an {\sl arbitrary} temperature $T$. The number of relativistic antibosons ``condensing'' in 
this manner is not fixed in principle \cite{Hak,Jost,Anch}. Qualitatively this means that
in contrast to the gas of {\sl neutral} non-relativistic bosons with $|\mu|\leqslant m$ at 
$T\to 0$, instead of entering into a condensate -- where they would physically remain as a 
part of the {\sl fixed} population of {\sl neutral} particles --  here antibosons can simply 
annihilate with bosons. 
Quantitatively such a disappearance yields the formally negative value of the corresponding 
{\sl average} occupation number \eqref{D_1} $n_T^{(-1)}(\epsilon=\varepsilon-|\mu|)<0$ for 
$m<\varepsilon<|\mu|$. This only emphasizes the narrower domain of possible single-particle 
interpretation of charged boson quantized fields \eqref{D_1} compared to fermionic fields 
\cite{Jost}, for which the average occupation numbers of single-particle states simultaneously 
have the meaning of the probability of their occupation and, unlike bosonic ones in 
\eqref{D_1}, should be positive \cite{Kvs_2,Jost}. Thus, a relativistic charged Bose gas 
differs significantly from a neutral non-relativistic Bose gas. 

Note that if we confine the chemical potential in the range $|\mu|\leqslant m$
\cite{Hak,HW_1,HW_2}, then we should conclude \cite{W_Ksm,Grb_Rb_1} that massless charged 
bosons could not have any non-zero chemical potential, $\mu_B\equiv 0$, and so could not 
manifest in equilibrium any non-zero charges. This is not the case in general, e.g. according 
to Weinberg \cite{W_Ksm}. Conversely, Section \ref{sec5_1} presents exact consistent equations 
of state that make it possible to reproduce his result for massless bosons with $|\mu|>0$.
However, the uniqueness of these equations of state for such a Bose gas depends on the chosen 
solution for $\mu$ (i.e., for $\phi^{(-1)}(\varkappa)$) among Eqs.~\eqref{500_2} with 
\eqref{50_BC_1}, \eqref{50_BC}, or \eqref{50_BC_0} (in contrast to the single solution 
\eqref{500_1} for the Fermi gas). 
This question concerns the remarkably rich structure of phase transitions accompanying BEC in 
this system.

\subsection{\bf Remarks on BEC.} \label{sec8_B}
Indeed, the high-temperature BEC of an ideal relativistic charged Bose gas with $m>0$ was 
suggested in \cite{HW_1,HW_2,Kap} to explain the phenomenon of spontaneous symmetry breaking.  
Being essentially different from the standard single-component low-temperature 
BEC \cite{Kvs_2,HW_3,Anch} for $\overline{Q}_B\ll m^3$ within ${\rm k}T<{\rm k}T_c\ll|\mu|=m$, 
it occurs for $\overline{Q}_B\gg m^3$ at $|\phi^{(-1)}|=\beta\ll 1$ within 
${\rm k}T_c>{\rm k}T\gg m=|\mu|$ with drastically different $T$-evolution. 
Now it implies simultaneous condensation of both charged components 
\cite{Hak,HW_1,HW_2,Kap,Sal} and similarly incorporates the usual reinterpretation 
\cite{Kvs_2} of expression \eqref{15} for the net charge density 
$\overline{Q}_B\longrightarrow\overline{Q}^\Delta_B=\overline{Q}_B-\overline{Q}^0_B$ as a net 
charge density of particles in excited states with $p>0$ only. This is necessary in the 
presence of the net charge density $\overline{Q}^0_B\neq 0$ of particles and antiparticles 
condensed in the ground state with $p=0$. 

The massless case provides only the conditions of high-temperature BEC \cite{HW_1,HW_2}, at 
least for $|\mu|=0$. Assuming that, according to \cite{W_Ksm}, $|\mu_B|\equiv|\mu|>m=0$ and 
relying on the evident continuity reasons for the function $\overline{Q}^0_B(m=0;\mu)$ at 
this domain, we come to the same reinterpretation for the bosonic case in \eqref{50}, 
\eqref{500_0}, and hence, in \eqref{50_0}, \eqref{500_2}, \eqref{50_BC_1}--\eqref{50_BC_0}, 
\eqref{50_BC_21}--\eqref{500_50} with corresponding substitution of 
$\varkappa\longrightarrow\varkappa_\Delta=\varkappa-\varkappa_0$ for non-zero 
condensate $\overline{Q}^0_B\neq 0$. 
This $\overline{Q}^0_B$ should vanish (or appear) at corresponding critical temperature 
$T_c(m=0;\mu)$. This temperature freezes e.g. the chemical potential as 
$\mu_B\to\mu_{c}=\,\text{const}$ \cite{Hak,Kvs_2,HW_1,Kap,Sal}, whereas 
$\overline{Q}^\Delta_B\to 0$ at least with $T\to 0$. 
Following above continuity reasons, we should select for this case only the branch 
\eqref{500_2}, \eqref{50_BC_1} 
(``Weinberg scenario'') with the root $\phi^{(-1)}_{\ll}(\varkappa)$ regular at 
$\varkappa=0$, shown on the left panel of Fig.~\ref{fig:phichi_1}, where the axis notation 
should be changed from $\varkappa$ to $\varkappa_\Delta$. Its approximation \eqref{50_BC_3} 
for $\varkappa\to\varkappa_\Delta$ with  
\beas
&& 
\varkappa_{0,\Delta}\equiv\frac{3\overline{Q}^{0,\Delta}_B}{2A_s ({\rm k}T)^3},\;\;\,
\mbox{ yields }\;\;\,\frac{3\overline{Q}_B }{2A_s (\pi{\rm k}T_c)^2}\approx\mu^{\ll}_{c}
\approx\frac{3\overline{Q}^\Delta_B}{2A_s(\pi{\rm k}T)^2}, \;\;\,\mbox{ whence }\;\;\, 
\overline{Q}^0_B\approx\overline{Q}_B\left[1-\left(\frac{T}{T_c}\right)^2\right], 
\label{8_1}
\eeas
for $T<T_c$ independently of this value $\mu^{\ll}_{c}\neq 0$. The expressions \eqref{8_1} 
reproduce the high-temperature non-perturbative results for the self-interaction models 
\cite{HW_2,Kap} as well as for the ideal Bose gas \cite{HW_1,Sal} and are consistent with the   
requirement that $T_c\to +\infty$ as $\mu_c\to m\to 0$. Their applicability domain, given in 
\cite{HW_1,HW_2,Kap,Sal} only as $T_c\geqslant T\gg 0$, for \eqref{50_BC_1}, \eqref{8_1} now 
is clarified at fixed $\overline{Q}_B$, as: 
\beas
&&
|\phi^{(-1)}_{\ll}(\varkappa_\Delta)|=\frac{|\mu^{\ll}_{c}|}{{\rm k}T}\ll
|\hat{\phi}^{(-1)}_{\ll}|=|\hat{\varkappa}|^{1/3},\quad \mbox{when} \quad  
|\varkappa_\Delta|\ll|\hat{\varkappa}|,\;\; \mbox{ so that}
\label{8_3} \\
&&
\frac{1}{\pi}\left(\frac{3\overline{Q}_B}{2A_s\mu^{\ll}_{c}}\right)^{1/2}=
{\rm k}T_c\geqslant{\rm k}T\gg\frac{1}{|\hat{\varkappa}|^{1/3}}\max\left\{|\mu^{\ll}_{c}|;
\left|\frac{3\overline{Q}^\Delta_B}{2A_s}\right|^{1/3}\right\}, \quad \mbox{for} \quad 
|\mu^{\ll}_{c}|\ll\left|\frac{3\overline{Q}_B}{2A_s}\right|^{1/3}\ll{\rm k}T_c.
\label{8_3_0} 
\eeas
The point is that the pattern of $T$-evolution for BEC given by \eqref{8_1}--\eqref{8_3_0} 
will change upon a further decrease of $T$ accompanied by an increase in $|\varkappa|$ 
and $|\varkappa_\Delta|$ up to $|\hat{\varkappa}|$. 
Because the root $\phi^{(-1)}_{\ll}(\varkappa)$ \eqref{50_BC_1}  has 
$\hat{\phi}^{(-1)}_{\ll}=\hat{\varkappa}^{1/3}$ as the bounds of its real values, then  
similarly to the standard case\footnote{For $\overline{Q}_B\to\overline{\rm n}$ the 
non-relativistic degeneration parameter  
$\overline{\delta}(\overline{\rm n},T)\equiv(\overline{\rm n}/g)[h^2/(2m\pi{\rm k}T)]^{3/2}$   
freezes as 
$\overline{\delta}(\overline{\rm n},T_C)=\overline{\delta}(\overline{\rm n}^\Delta,T)=
\zeta(3/2)$ together with freezing $\mu_{\rm NR}=0$, i.e. 
$\overline{\rm n}^\Delta=\overline{\rm n}_C(T)$ is a critical concentration 
\cite{Kvs_2}.}, its freezing at $T_{C1}$ also freezes at $T\leqslant T_{C1}\ll T_c$ this 
corresponding to the exact value of dimensionless degeneration parameter $\varkappa$ as   
\beas
&&
\varkappa_{C1}\equiv\frac{3\overline{Q}_B}{2A_s({\rm k}T_{C1})^3}=\hat{\varkappa}=
\frac{3\overline{Q}^{\Delta}_B}{2A_s({\rm k}T)^3}\equiv\varkappa_\Delta(T),\;\;
\mbox{ whence }\;\;
\frac{\overline{Q}^{\Delta}_B}{\overline{Q}_B}=\left(\frac{T}{T_{C1}}\right)^3, \quad 
\overline{Q}^0_B=\overline{Q}_B\left[1-\left(\frac{T}{T_{C1}}\right)^3\right], 
\label{8_4} \\
&&
\mbox{for }\;\;{\rm k}T_{C1}=\left(\frac{3\overline{Q}_B}{2\hat{\varkappa}A_s}\right)^{1/3}, 
\quad \; \mu^{\ll}_{C1}(T)=\hat{\phi}^{(-1)}_{\ll}{\rm k}T=\hat{\varkappa}^{1/3} {\rm k}T, 
\quad \mbox{so that} \quad  0\leqslant\frac{\overline{Q}^{0,\Delta}_B}{\overline{Q}_B}
\leqslant 1.
\label{8_4_0}
\eeas
Thus, similarly to the standard case \cite{Kvs_2}, the curves of corresponding phase 
transitions are determined by \eqref{47_0}, \eqref{8_1}, \eqref{8_4}, \eqref{8_4_0} as   
$\widehat{\Pi}_B(T)=\Pi^{(-1)}\left(T,\mu_B(T)\right)$ for  
$\mu_B\longrightarrow\mu^{\ll}_{C1}(T),\;\mu^{\ll}_c$. They are   
\beas
&&
\widehat{\Pi}^{\ll}_{C1}(T)=\frac{A_s}{3}(\pi{\rm k}T)^4\frac{31}{45}, \quad 
\overline{Q}^{\Delta}_B=\overline{Q}_{C1}(T)=\frac 2{3}A_s\hat{\varkappa}({\rm k}T)^3=
\sgn(\hat{\varkappa})\left(\frac{2}{3}\right)^{5/2}A_s(\pi{\rm k}T)^3,
\quad 0<T\leqslant T_{C1},\;\; \mbox{ or} 
\label{8_5} \\
&&
\widehat{\Pi}^{\ll}_{c}(T)=
\frac{A_s}3\left[\frac{2}{15}\left(\pi{\rm k}T\right)^4+\left(\pi{\rm k}T\right)^2
\left(\mu^{\ll}_{c}\right)^2-\frac{\left(\mu^{\ll}_{c}\right)^4}{4}\right], \quad 
\overline{Q}^{\Delta}_B=\overline{Q}_{c}(T)=\frac{2}{3}A_s\mu^{\ll}_c(\pi{\rm k}T)^2,
\quad T_{C1}\ll T\leqslant T_c, \quad 
\label{8_6} 
\eeas
with $|\mu^{\ll}_{c}|\ll |\mu^{\ll}_{C1}(T_{C1})|$.
So the conditions \eqref{8_6} are equivalent to \eqref{8_3}, \eqref{8_3_0} with the relations 
\eqref{8_1}, and admit $T_c=+\infty$ for $\mu^{\ll}_{c}=0$ in accordance with \cite{HW_1}. 
This scenario can restrict the entire $T$ evolution to the solution 
$\phi^{(-1)}_{\ll}(\varkappa_\Delta)$ \eqref{50_BC_1} only in its interval 
$|\varkappa_\Delta|\leqslant|\hat{\varkappa}|<|\overline{\varkappa}|$. 

Nevertheless, other essentially different scenarios can be realized. 
Abandonment of above continuity condition at $\varkappa=0$ switches on scenarios depicted 
on both right panels of Fig.~\ref{fig:phichi} and Fig.~\ref{fig:phichi_1}. Here the points 
$\overline{a}_{\pm}$ \eqref{500_50} correspond to the case, when all the net charge of an ideal 
gas of massless bosons, and so its excess charge density $\overline{Q}_B\neq 0$ reside in the 
BEC, i.e. in the ground state: $\overline{Q}^{0}_B=\overline{Q}_B$. Then the $T$-evolution of 
chemical potentials corresponding to the still fixed $\varkappa_\Delta=0$ is given by 
\eqref{500_50}.
Both points $\overline{a}_{\pm}$ \eqref{500_50} are starting points for the two independent 
scenarios \eqref{50_BC} and \eqref{50_BC_0} of further $\varkappa_\Delta$-evolution, and are 
connected by the phase transition \eqref{8_2}, which does not change correspondence of 
particles type to the $\sgn(\mu)$, being opposite for these two scenarios. 

For the domains   
$|\hat{\varkappa}|<|\varkappa_\Delta|<|\overline{\varkappa}|$ 
all the three scenarios of $\phi^{(-1)}(\varkappa_\Delta)$ follow the solution 
$\phi^{(-1)}_{\gg}(\varkappa_\Delta)$ \eqref{500_2} at least from the points $a_{\pm}$ 
\eqref{500_3}. 
The first of them \eqref{500_2}, \eqref{50_BC_0} on the right panel of Fig.~\ref{fig:phichi} 
remains  continuous at these points. 
However the second \eqref{500_2}, \eqref{50_BC_1} and third \eqref{500_2}, \eqref{50_BC} 
scenarios on the left and right panels of Fig.~\ref{fig:phichi_1} have at these points 
\eqref{500_3} the discontinuities \eqref{8_20}, corresponding to the another phase 
transitions, where the correspondence of particles type to $\sgn(\mu)$ is changed to the 
opposite one. Thus, this phase transition can accompany the aforementioned BEC, described by 
equations \eqref{8_4}--\eqref{8_5} when the charge density of particles in excited states will 
exceed its critical value $\overline{Q}_{C1}(T)$ \eqref{8_5} i.e. \eqref{8_20} at given 
temperature $T<T_{C1}$. 

All of this demonstrates that, since the condensate is in fact introduced into Eq.~\eqref{15} 
or \eqref{50} ``by hand'' \cite{Hak,HW_1,Kvs_2,Anch} via a reinterpretation such as 
\eqref{8_1} or \eqref{8_4}, the principal-value prescription \eqref{43} used here does not by 
itself exclude BEC for any $m\geqslant 0$. 
As is clear also from \eqref{4}--\eqref{8}, for $m>0$ only one of charged components in 
\eqref{15} can undergo low-temperature condensation \cite{HW_3,Anch}, since the latter implies 
the limit $|\mu|-m\equiv\mu_{\rm NR}\to -0$. 

However, according to \cite{HW_1,HW_2,Sal}, this restriction does not apply to the  
high-temperature massive and/or massless Bose gas of particles and antiparticles, which 
exhibits spontaneous Bose condensation of both of its charged components simultaneously with 
the infinite value of its critical temperature $T_c=+\infty$ for $|\mu|=m=0$, manifesting also 
by the limit $\ell\to+\infty$ in \eqref{7}, \eqref{8_0} with the modification, given by 
\eqref{500_9}. This modification concerns here only massless case \eqref{8_0}, because both 
charged components undergo the BEC now, unlike the low-temperature massive case. 
Moreover, the difference between these two cases also manifests itself in the different factors 
$\ell^{1/3}$ for $m>0$ in \eqref{8} and $\ell^{2/3}$ for $m=0$ in \eqref{8_0} preceding the 
singular average populations of the corresponding ground states (cf.\ Appendix \ref{sec11}). 
The zero value of the limit in \eqref{500_9} does not imply identically zero chemical 
potential for the corresponding ``limiting'' massless charged Bose gas. This is only existence 
condition of this limit.  
On the contrary, the relations \eqref{8_1} or \eqref{8_4}--\eqref{8_6} describe spontaneous 
high-temperature BEC of the equilibrium charged gases for constant $|\mu^{\ll}_c|>m=0$ or 
$\mu^{\ll}_{C1}(T)\neq 0$ with corresponding finite critical temperature $T_c$ or $T_{C1}$ 
for finite $\overline{Q}_B$. 

\subsection{\bf Remarks on Neutrinos.} \label{sec8_C}
It is worth noting that if there is no fixed, stable, non-zero excess background for each of 
the mutually commuting conserved leptonic charges $L_\alpha$ ($\alpha=e,\mu,\tau$), which is 
necessary to maintain the equilibrium state of the neutrino-antineutrino gas (similar to the 
above non-zero baryon background of electric charge $\varrho N_A\overline{\rm q}$ for the 
equilibrium electron-positron gas), then, under the conditions of equilibrium, conservation  
and leptonic neutrality of the entire system, this means again a zero value of the 
corresponding density $\overline{Q}^{(+1)}_\alpha(T,\{\mu_\lambda\})\equiv 0$, 
and consequently, $\overline{Q}^{(+1)}_i(T,\mu_{\nu_i})=0$ and $\mu_{\nu_i}=0$.
Nevertheless, even in this case, the obtained above thermodynamic functions with 
$\mu_\nu\neq 0$, as generating functions of this parameter, are also useful for neutrino case 
for calculations of different characteristics like isothermal compressibility, fluctuations, 
etc. \cite{Hak,Kvs_2} at $\mu_\nu =0$.      

However it is well known \cite{W_Ksm}, that ``{\sl the only truly conserved quantum 
numbers in the $SU(3)\times SU(2)\times U(1)$ standard model are those associated with gauge 
symmetries — the electroweak isospin generator $T_3$, the electroweak hypercharge $Y$ (defined 
so that the electric charge in units of $e$ is $T_3-Y$), and a pair of generators of the 
$SU(3)$ gauge group of quantum chromodynamics — together with $B-L$, the total baryon
number minus the total lepton number...}''. Thus, the universe indeed has a non-zero total 
leptonic background $L=\sum_{\alpha=e,\mu,\tau}L_\alpha$. So, the neutrino-antineutrino gas 
with non-zero chemical potential $\mu_{\nu_i}$ of its massive (with mass $m_i$) or massless 
states truly makes sense and is widely used \cite{W_Ksm,Grb_Rb_1}, at least as approximation. 
To this end the following linear relations \cite{W_Ksm} \#(3.3.7), \#(3.3.14) are important: 
\beas
&&
\mu_{\nu_i}=\sum_{\alpha=e,\mu,\tau}\mu_\alpha \overline{\rm q}_{\alpha i}, \qquad 
\overline{Q}^{(+1)}_\alpha(T,\{\mu_\lambda\})=\sum_{i=1,2,3}\overline{\rm q}_{\alpha i}
\overline{Q}^{(+1)}_i(T,\mu_{\nu_i}),  
\label{8_nu}
\eeas
where in the equilibrium state, each particle of type $i$ carries the value 
$\overline{\rm q}_{\alpha i}$ of an independently conserved charge quantum number  
$L_\alpha$, and where $\overline{Q}^{(+1)}_\alpha$ or $\overline{Q}^{(+1)}_i$ are the 
concentrations differences for particles and antiparticles of the corresponding sort $\alpha$ 
or type $i$, similar to \eqref{15}. 
Expressions such as $\mu_\alpha Q_\alpha$, which are used in \cite{HW_2} for the 
$O(N)$-symmetric boson model, are also a special consequence of \eqref{8_nu}. 

\section*{Acknowledgements}

The authors are grateful to A.\,E.\ Rastegin, D.\,V.\ Naumov, D.\,S.\ Gorbunov, 
A.\,A.\ Shishmarev, S.\,V.\ Lovtsov, N.\,V.\ Ilyin, and Yu.\,A.\ Markov for useful discussions 
and valuable comments.

\appendix
\section{} \label{sec9}

The representation \eqref{41} can be obtained independently by a completely different method 
of the work \cite{Bln_Rd}, whose simplified generalization is reproduced below for 
completeness and to demonstrate the essential role of the integrals in the sense of 
principal value. Following \cite{Guess,Bln_Rd}, we define the Mellin transform of   
$P^{(\eta)}_-(T,\mu)=P^{(\eta)}_-(\beta,\phi)$ \eqref{9} in variables \eqref{17} 
over the variable $y=e^{-\phi}$, for $\varepsilon=\varepsilon_0 x$, as:
\beas
&&  
P^{(\eta)}_-(\beta,\phi)\equiv\frac{A_s}{3}({\rm k}T)^4{\cal L}^{(\eta)}_P(\beta,\phi), 
\; \qquad \; {\cal L}^{(\eta)}_P(\beta,\phi)=
\beta^4\int\limits^\infty_1\frac{dx(x^2-1)^{3/2}}{e^{\beta x}y+\eta},  
\label{A_1}  \\
&& 
{\cal M}^{(\eta)}(t,\beta)=\int\limits^\infty_0 dy\,y^{t-1}{\cal L}^{(\eta)}_P(\beta,\phi)=
{\cal Z}^{(\eta)}(t)\beta^4\int\limits^\infty_1 dx(x^2-1)^{3/2}e^{-\beta tx}=
3{\cal Z}^{(\eta)}(t)\frac{\beta^2}{t^2}K_2(\beta t), 
\label{A_2} \\
&& 
\mbox{where }\;
{\cal Z}^{(\eta)}(t)\equiv{\rm v.p.}\int\limits^\infty_0 \frac{d\omega\,\omega^{t-1}}
{\omega+\eta}=\frac{\pi}{\sin \pi t}\left[\delta_{\eta,1}-\delta_{-\eta,1}\cos \pi t \right]=
\frac{\eta \pi}{\sin \pi t}+\delta_{-\eta,1}\pi\tan\frac{\pi t}2,
\label{A_3} \\
&& 
\mbox{for }\; \omega=e^{\beta x}y,\;\;\mbox{ with }\;\;
K_2(z)=\frac{z^2}3\int\limits^\infty_1 dx(x^2-1)^{3/2}e^{-zx},\;\,\mbox{ and where for }\;\,
 h_m=\sum^m_{k=1}\frac{1}k, 
\label{A_4} \\
&&  
K_2(z)=-I_2(z)\left[\gamma_\ni+
\ln\left(\frac{z}2\right)\right]+\frac{1}2\left(\frac{2}z\right)^2-\frac{1}2+
\frac{1}2\left(\frac{z}2\right)^2\sum^\infty_{m=0}\left(\frac{z}2\right)^{2m}
\frac{h_m+h_{m+2}}{m!(m+2)!}, 
\label{A_5} 
\eeas 
denotes the Macdonald function (the modified Bessel function of the third kind), while 
$I_2(z)$ represents the modified Bessel function of the first kind, $\gamma_\ni$ is Euler's 
constant \cite{Gr_R,VTF_2}, and the principal value \eqref{A_3} again refers to the bosonic 
case $\eta=-1$. Inversion of this transformation leads for \eqref{10} to a contour integral, 
elegantly calculated in \cite{Bln_Rd} for the first ``fermion'' term of \eqref{A_3} only, by a 
suitable deformation of the integration contour from the direct line with $0<C<1$ for
\beas
&& 
\Pi^{(\eta)}(\beta,\phi)\equiv\frac{A_s}{3}({\rm k}T)^4{\cal L}^{(\eta)}(\beta,\phi), \qquad 
{\cal L}^{(\eta)}(\beta,\phi)={\cal L}^{(\eta)}_P(\beta,\phi)+{\cal L}^{(\eta)}_P(\beta,-\phi), 
\label{A_6} \\
&& 
{\cal L}^{(\eta)}_P(\beta,\phi)=\frac{1}{2i\pi}\int\limits^{C+i\infty}_{C-i\infty} dt\,
y^{-t}\,{\cal M}^{(\eta)}(t,\beta), \qquad {\cal L}^{(\eta)}(\beta,\phi)=\frac{1}{i\pi}
\int\limits^{C+i\infty}_{C-i\infty} dt \cosh\phi t\,{\cal M}^{(\eta)}(t,\beta), 
\label{A_7}
\eeas                
into a conventional contour in the complex plane $t$ employed for evaluating the integrals in 
the sense of Cauchy principal value, consisting of the intervals of the imaginary axis 
$t=i\tau$: $-\infty<\tau<-C$ and $C<\tau<+\infty$, where $\ln t=\ln|\tau|+i(\pi/2)\sgn(\tau)$, 
and of a semicircle of radius $C\to 0$ with $t=Ce^{i\vartheta}$ and $-\pi/2<\vartheta<\pi/2$, 
where $\ln t=\ln C+i\vartheta$. So, 
${\cal L}^{(\eta)}(\beta,\phi)={\cal L}^{(\eta)}_{(C)}+{\cal L}^{(\eta)}_{(J)}$, and according 
to \eqref{A_5}:
\beas
&& 
{\cal L}^{(+1)}_{(C)}(\beta,\phi)=3\beta^2 \int\limits^{\pi/2}_{-\pi/2} d\vartheta\,
\frac{\cosh\phi t\,K_2(\beta t)}{t\sin\pi t},\qquad {\cal L}^{(+1)}_{(J)}(\beta,\phi)=
-3\pi\beta^2 \int\limits^{+\infty}_{C} d\tau\,
\frac{\cos\phi\tau\,J_2(\beta\tau)}{\tau^2\sinh\pi\tau}, 
\label{A_8} \\
&& 
\mbox{where with }\;C\to 0:\;
K_2(\beta t)=\frac{1}2\left(\frac{2}{\beta t}\right)^2-\frac{1}2+
\frac{1}2\left(\frac{\beta t}{2}\right)^2\left[\frac{h_2}2-\gamma_\ni-
\ln\left(\frac{\beta t}2\right)\right]+O(t^4),
\label{A_9} \\
&&  
\mbox{and for }\;t=i\tau:\;
K_2(i\beta\tau)=i\frac{\pi}2\,\sgn(\tau) J_2(\beta\tau)+{\cal A}(\tau^2),\;\;\;
\left[\int\limits^{+\infty}_{C}+\int\limits^{-C}_{-\infty}\right] d\tau\,
\frac{\cos\phi\tau\,{\cal A}(\tau^2)}{\tau^2\sinh\pi\tau}=0.  
\label{A_10} \\
&& 
\mbox{Then }\;
{\cal L}^{(+1)}_{(C)}(\beta,\phi)=\frac{7\pi^4}{60}+\frac{\pi^2\phi^2}2+
\frac{\phi^4}4-\frac{\beta^2}4\left(\pi^2+3\phi^2\right)+\frac{3}8\beta^4
\left[\frac{3}4-\gamma_\ni-\ln\left(\frac{\beta C}2\right)\right], 
\label{A_11}
\eeas 
where \eqref{A_9} is used in the expansion of the integrand in ${\cal L}^{(+1)}_{(C)}$ as 
$|t|=C\to 0$ and the contribution \eqref{A_10} to the second integral \eqref{A_8} from the 
even part ${\cal A}(\tau^2)$ of the Macdonald function vanishes also in the sense of the 
principal value as $C\to 0$ and $\tau\to\pm\infty$ \cite{VTF_1}. The integral representation 
of the remaining Bessel function \cite{Gr_R,VTF_2} then subsequently yields the second 
integral, with $w(x)=\phi+\beta x$ with $C\to 0$:
\beas
&& 
J_2(\beta\tau)=\frac{(\beta\tau)^2}{3\pi} \int\limits^{1}_{-1} dx\left(1-x^2\right)^{3/2}
\cos(\beta\tau x),\quad {\cal L}^{(+1)}_{(J)}(\beta,\phi)=
-\beta^4 \int\limits^{1}_{-1} dx\left(1-x^2\right)^{3/2} \int\limits^{+\infty}_{C} 
d\tau\,\frac{\cos\left(\tau w(x)\right) }{\sinh\pi\tau},
\nonumber 
\eeas 
where, according to the formulas from \cite{VTF_1} \S 1.7.2., and ultimately, taking into 
account \eqref{22}, for ${\cal L}^{(+1)}_{(J)}$ and then for ${\cal L}^{(+1)}$, one finds:
\beas
&& 
-\int\limits^{+\infty}_{C} d\tau\,\frac{\cos\left(\tau w\right)}{\sinh\pi\tau}=
-\int\limits^{+\infty}_{C} \frac{d\tau}{\sinh\pi\tau}+
\int\limits^{+\infty}_{C} d\tau\,\frac{1-\cos\left(\tau w\right)}{\sinh\pi\tau}
\,\stackunder{C\to 0}{\longrightarrow}\frac{1}{\pi}\ln\frac{\pi C}{2}+
2\int\limits^{+\infty}_{0} d\tau\,\frac{\sin^2\left(\tau w/2\right)}{\sinh\pi\tau}
\nonumber \\
&&  
=\frac{1}{\pi}\ln\frac{\pi C}{2}+
\frac{1}{2\pi}\left[\psi\left(\frac{1}2+\frac{iw}{2\pi}\right)+
\psi\left(\frac{1}2-\frac{iw}{2\pi}\right)-2\psi\left(\frac{1}2\right)\right]. 
\nonumber \\
&&   
\mbox{Whence: }\; 
{\cal L}^{(+1)}_{(J)}(\beta,\phi)=\frac{3}8 \beta^4\left[\gamma_\ni+\ln(2\pi C)\right]+
\frac{\beta^4}{2\pi} \int\limits^{1}_{-1} dx\left(1-x^2\right)^{3/2}
\Psi_F\left(w(x)\right),
\nonumber  \\
&&  
{\cal L}^{(+1)}(\beta,\phi)={\cal L}^{(+1)}_{(C)}+{\cal L}^{(+1)}_{(J)}=
\frac{7\pi^4}{60}+\frac{\pi^2\phi^2}2+\frac{\phi^4}4-
\frac{\beta^2}4\left(\pi^2+3\phi^2\right)
\label{A_12}\\
&&  
+\frac{3}8\beta^4\left[\frac{3}4+\ln\left(\frac{4\pi}{\beta}\right)\right]+
\frac{\beta^4}{2\pi} \int\limits^{1}_{-1} dx\left(1-x^2\right)^{3/2}\Psi_F\left(w(x)\right). 
\nonumber
\eeas 
Substitution of \eqref{A_12} into \eqref{A_6} yields \eqref{41} for $\eta=1$. 
The cancellation of the logarithmic divergence of the form $\ln C$ is obviously closely 
related to the choice of the integration contour according to the principal value prescription. 
According to \eqref{A_3}, the bosonic integral 
${\cal L}^{(-1)}=-{\cal L}^{(+1)}+\Delta{\cal L}^{(-1)}$ contains the fermionic integral 
\eqref{A_12} together with the additional term $\Delta{\cal L}^{(-1)}$, which, upon the same 
necessary contour deformation, is likewise split into corresponding analogous contributions 
from the imaginary axis and the semicircle:
\beas
&&  
\Delta{\cal L}^{(-1)}=\frac{3\beta^2}{i} \int\limits^{C+i\infty}_{C-i\infty} 
\frac{dt}{t^2}\tan\frac{\pi t}2 \cosh\phi t\,K_2(\beta t)=
\Delta{\cal L}^{(-1)}_{(C)}+\Delta{\cal L}^{(-1)}_{(J)}, \;\; \mbox { for }\; 
t=Ce^{i\vartheta},\;\;\, C\to 0,\,\;\mbox { with}
\nonumber \\
&& 
\Delta{\cal L}^{(-1)}_{(C)}=3\beta^2 \int\limits^{\pi/2}_{-\pi/2} d\vartheta\,
\tan\frac{\pi t}2\,\frac{\cosh\phi t}{t}\,K_2(\beta t), \quad 
\Delta{\cal L}^{(-1)}_{(J)}=3\pi\beta^2 \int\limits^{+\infty}_{C} 
\frac{d\tau}{\tau^2}\tanh\frac{\pi\tau}2\cos(\phi\tau)J_2(\beta\tau),
\nonumber
\eeas 
which are evaluated similarly to the fermion case, by utilizing the same expansions and the 
integral representations, and the same parity properties of the integrands in \eqref{A_9}, 
\eqref{A_10}. So that: 
\beas
&&  
\Delta{\cal L}^{(-1)}_{(C)}(\beta,\phi)=\frac{\pi^4}4-\frac{3}4\pi^2\beta^2+
\frac{3}2\pi^2\phi^2,  \;\; \mbox { and by using:  }\;\;
\tanh\frac{\pi\tau}2=1+2\sum^\infty_{k=1}(-1)^k e^{-k\pi\tau}, 
\nonumber \\
&&  
\mbox {for }\;\;
\Delta{\cal L}^{(-1)}_{(J)}(\beta,\phi)=\beta^4 \int\limits^{1}_{-1} dx
\left(1-x^2\right)^{3/2} \int\limits^{+\infty}_{0} d\tau\tanh\frac{\pi\tau}2
\cos\left(\tau w(x)\right),
\nonumber  
\eeas 
according to \cite{VTF_1} \#1.7.4.(33) or \cite{Gr_R} \#3.98.(7),   
\cite{Pr_Br_Mr} \#2.5.46.(11), and incorporating \eqref{22} and \eqref{23} into the second 
integral, also converging now at $C\to 0$, we obtain:
\beas
&& 
\int\limits^{+\infty}_{0} d\tau\tanh\frac{\pi\tau}2\cos\left(\tau w\right)=
\pi\delta(w)+\frac{1}{2\pi}\left[\Psi_F(w)-\Psi_B(w)\right], 
\;\mbox{ where }\;\pi\delta(w)=\int\limits^{+\infty}_{0} d\tau\,\cos\left(\tau w\right). 
\nonumber \\
&& 
\mbox{Whence: }\; 
{\cal L}^{(-1)}(\beta,\phi)=\frac{8\pi^4}{60}+\pi^2\phi^2-\frac{\phi^4}4-
\frac{\pi^2\beta^2}2 +\frac{3}4\beta^2\phi^2+\pi\theta(\beta^2-\phi^2)(\beta^2-\phi^2)^{3/2}
\nonumber \\
&&  
-\frac{3}8\beta^4\left[\frac{3}4+\ln\left(\frac{4\pi}{\beta}\right)\right]-
\frac{\beta^4}{2\pi} \int\limits^{1}_{-1} dx\left(1-x^2\right)^{3/2}\Psi_B\left(w(x)\right). 
\label{A_13} 
\eeas
Substituting \eqref{A_13} into \eqref{A_6} yields \eqref{41} for $\eta = -1$.

\section{} \label{sec10}  

Here the analytical and asymptotic properties \eqref{58_2} of expansion \eqref{58_1} are 
verified via direct asymptotic estimates of the function
\beas
&&                 
{Y}_r(z)\equiv\sum^r_{k=0}\frac{2\,(2r)!\,\left(z/2\right)^{2k}}
{(2r-2k)!k!(k+1)!(k+2)} \stackunder{r\gg 1}{\longrightarrow}   
\int\limits^{r}_{0}\frac{\pi^{-1}\,r^{2r+1/2} \;\,dk\,z^{2k}}
{(r-k)^{2r-2k+1/2}k^{2k+1/2}(k+1)^{3/2}(k+2)}
\label{63_10} \\
&&  
=\int\limits^{1}_{0}\frac{[\pi r^2]^{-1}\,d\xi\exp\left\{2r\xi\ln z\right\}
\left[(1-\xi)^{(1-\xi)}\xi^{\xi}\right]^{-2r}}
{[\xi(1-\xi)]^{1/2}\left(\xi+\frac{1}r\right)^{3/2}(\xi+\frac{2}r)}\equiv 
\int\limits^{1}_{0}\frac{[\pi r^2]^{-1}\,d\xi\,\exp\left\{2r\,f(\xi)\right\}}
{[\xi(1-\xi)]^{1/2}\left(\xi+\frac{1}r\right)^{3/2}(\xi+\frac{2}r)} 
\nonumber \\
&& 
\sim \frac{\left[r^{5/2}\sqrt{\pi}\right]^{-1}\,\exp\left\{2r\,f(\xi_z)\right\} }
{[-f^{\prime\prime}(\xi_z)\,\xi_z(1-\xi_z)]^{1/2}\left(\xi_z+\frac{1}r\right)^{3/2}
(\xi_z+\frac{2}r)}= \frac{\left[r^{5/2}\sqrt{\pi}\right]^{-1}\,(1+z)^{2r+5/2}}
{\left[\frac{1}r+z(1+\frac{1}r)\right]^{3/2}\left[\frac{2}r+z(1+\frac{2}r)\right]}\equiv 
{Y}^{(\text{as})}_r(z), 
\label{62_0} \\
&&  
\left\{\begin{array}{cc} 
\displaystyle \;\mbox{ for }\; k=r\xi,\;\, \mbox{ with }\;\,\xi_z=\frac{z}{1+z}=\frac{1}{1+b},
\;\;\, &  r\gg 1,  \\
\displaystyle  \Upsilon^{(\text{as})}_r(b)\equiv 
b^{2r}{Y}^{(\text{as})}_r\left(\frac{1}b\right)\simeq 
\frac{(1+b)^{2r+5/2}}{r^{5/2}\sqrt{\pi}},\;\;\,&  r\to\infty, \\ 
\displaystyle 
\!\!\!\!\!\!\!\!\!\!
\overline{Y}^{(\text{as})}_r(z)\equiv \overline{\Upsilon}^{(\text{as})}_r(b) \simeq 
\frac{(1+b)^{5/2}}{r^{5/2}\sqrt{\pi}}, &  r\to\infty,  
\end{array}\right\}, \;\; 
{Y}^{(\text{as})}_r(z)\simeq
\left\{\begin{array}{ccc} \displaystyle 
\frac{(1+z)^{2r+5/2}}{\left(zr\right)^{5/2}\sqrt{\pi}},\;\;\; & z>0, \quad &  r\to\infty,   \\
\displaystyle  \frac{2^{2r+5/2}}{r^{5/2}\sqrt{\pi}}, &  z=1,\;\;\; & r\to\infty,  \\
\displaystyle  \frac{1}{2\sqrt{\pi}}, &  z=0, & r\geqslant 0. 
\end{array} \right.
\label{62} 
\eeas
The estimate ${Y}^{(\text{as})}_r(z)$ \eqref{62_0} of ${Y}_r(z)$ is uniform in $z\geqslant 0$ 
as $r\to\infty$, it is exact at $z=1$ in \eqref{62} as the value \eqref{63_0} and is finite at 
$z=0$, which is smaller by a factor of $2\sqrt{\pi}$ than the exact value derived from 
\eqref{63_1}, and also does not depend on $r$. At $b=0$ the estimate 
$\Upsilon^{(\text{as})}_r(0)\equiv \overline{\Upsilon}^{(\text{as})}_r(0)$ in \eqref{62} 
is half the exact value \eqref{63_2} of $\Upsilon_r(0)$ as $r\to\infty$. These estimates 
follow from the Stirling's formula \cite{VTF_1}: 
\beas
&& 
\frac{(k+\alpha)!}{(k+\alpha)}\equiv \Gamma(k+\alpha)\approx
\left(\frac{2\pi}{k+\alpha}\right)^{1/2} \left(\frac{k+\alpha}{e}\right)^{k+\alpha}
\stackunder{k\to\infty}{\longrightarrow}\sqrt{2\pi}\,k^{\alpha-1/2}
\left(\frac{k}{e}\right)^{k},
\nonumber 
\eeas
whose first version allows one to avoid non-integrable singularities at the ends of 
integration interval, when replacing the sum \eqref{63_10} with integral, estimated then by 
the saddle-point method \eqref{62_0} with $f^{\prime}(\xi_z)=0$ at $\xi_z$ \eqref{62}.  

\section{} \label{sec11} 

An interesting observation should be noted here, that is not yet well understood even though 
it holds true without any exception.
Recall that, as claimed above, the smooth transition from para- to Bose-statistics as a 
limit \eqref{3} at $\ell\to+\infty$ is possible explicitly for \eqref{2}, \eqref{12}, 
\eqref{29} only for the non-degenerate region at $|\mu|<m$. 
Otherwise, one encounters complications due to the appearance of functions of rank $\ell$ that 
grow without bound, such as its positive powers. 

Nevertheless, notably, this limiting transition can be formally made for all these and other 
representations of the state functions of ``$\ell$''-gases at any $|\mu|\gtrless m$, by means 
of the following heuristic renormalization recipe for any observable physical quantities. 
When substituting expressions \eqref{20_0} and \eqref{21}–\eqref{25} into relations \eqref{28}, 
\eqref{29}, \eqref{500_4}–\eqref{500_9}, \eqref{56_0}, \eqref{60_0}, and \eqref{60_L} 
(including $\Psi_{[\ell]}$ and $\Phi^{[\ell]}$) the transition to Bose statistics for any sum 
of explicit functions of rank $\ell$ is performed by taking into account the asymptotic 
behavior of each term -- either as $\ell\to +\infty$, if this exists, or, otherwise as 
$\ell\mapsto\widehat{\ell} \to\eta=-1$. In other words, if a given explicit function of the 
rank diverges in the limit $\ell \to +\infty$, the rank $\ell$ is replaced by a renormalized 
rank $\widehat{\ell}$ approaching $\eta=-1$, thereby ensuring finite function values 
(for example, this applies to any positive powers of rank).

Note that there are contributions, such as the last term of the integral representation 
\eqref{25} in \eqref{29} that ensure convergence to the same limit via both methods. E.g. in 
the sense of the principal value at $t=w$ and $|t|\to\infty$, for any finite $w$ it leads to: 
\begin{alignat}{2}
&
\lim_{\widehat{\ell}\to -1}\Psi_{[\widehat{\ell}]}(w)=2\pi^2\delta(w)-\Psi_B(w), \quad 
\text{due to} \quad  
\lim_{\widehat{\ell}\to-1}\Phi^{[\widehat{\ell}]}(w)=\lim_{\ell\to+\infty}\Phi^{[\ell]}(w)=
\Phi^{(-1)}(w),                             
\label{C_1} \\ 
& 
~\text{for} \quad \Phi^{[\ell]}(w)=
\Phi^{(-1)}(w)-(\ell+1)\Phi^{(-1)}\left((\ell+1)w\right), \quad \text{since}\;\;
\lim_{\widehat{\ell}\to-1}(\widehat{\ell}+1)\Phi^{(-1)}\left((\widehat{\ell}+1)w\right)\equiv
\label{C_2}  \\
&
\equiv\lim_{\widehat{\ell}\to-1}{\rm v.p.}\int\limits^\infty_0\frac{2\;dt\;t}{(t^2-w^2)}
\left[\frac{\widehat{\ell}+1}{e^{(\widehat{\ell}+1)t}-1}\right]=
\text{v.p.}\int\limits^\infty_0\frac{2\;dt}{(t^2-w^2)}=
\text{v.p.}\int\limits^\infty_{-\infty}\frac{dt}{w(t-w)}=0, 
\nonumber \\
&
\mbox{with the same result for }\;
\lim_{\ell\to+\infty}(\ell+1)\Phi^{(-1)}\left((\ell+1)w\right)=0. 
\label{C_3}  
\end{alignat}
This provides a partial justification for above renormalization procedure, where 
rank $\ell$ is considered as regularization parameter, which may in turn it selfs directly 
undergo renormalization to obtain renormalized observables. 

On the one hand, these non trivial limiting behaviors of the obtained representations
may be interpreted as an intrinsic feature of the parastatistical formalism and/or a 
manifestation of the conventionality of parastatistics, frequently discussed in the literature 
\cite{Gvr,Bakr}. 

On the other hand, as shown by the first relation \eqref{8}, written as 
$n_{T=0}^{[\ell\to\infty]}(\varepsilon-\mu)=\ell^{1/3}{\cal N}\,
\delta\left(\varepsilon-m\right)$ with constant ${\cal N}>0$ \cite{Kvs_2}, the 
parastatistics parameter $\ell$ really serves as an effective (discrete) regularization 
parameter for the single-component contribution of the ``low-temperature'' Bose condensate 
into the ground state at $T\to 0$, which formally arises here as a limit 
$\varepsilon^{[\ell]}_F-m\to +0$ \eqref{7} (from the side of the continuous spectrum). 
The aforementioned heuristic renormalization procedure \eqref{C_1}, which is thus meaningful 
only for the mixture of charged gases of particles and antiparticles under consideration, 
implies for positive $\ell\mapsto\widehat{\ell}$-powers in physical observables the limit 
$\widehat{\ell}\to -1$ instead of $\ell\to +\infty$. 
Due to the change of sign of the factor $\widehat{\ell}^{1/3}\to -1$, it automatically 
converts this single-component contribution of massive charged ``$\ell$''-paraparticles with 
$\mu^{[\ell]}_-=\varepsilon^{[\ell]}_F\to m+0$ into the contribution of charged bosons with 
$-\mu^{(-1)}_-\to m-0$ in the difference \eqref{15} of their concentrations. 

At the same time, the factor $\widehat{\ell}^{2/3}$ for both massless charged components of 
this gas in \eqref{8_0} reflects the simultaneous character of spontaneous high-temperature 
BEC mentioned in Section \ref{sec8}. Together with \eqref{500_1}, \eqref{500_2}, this 
shows the self-consistency with each other of our above definitions of chemical potentials of 
particles and antiparticles simultaneously for Bose-, Fermi-, and para-statistics, as for 
$m>0$ in \eqref{1}, \eqref{5}, as well for $m=0$ in Section \ref{sec5_1}, and with this 
heuristic renormalization recipe. 

\clearpage 


\end{document}